# Learning Matter from Differentiable Nuclear Charge Measures with Exact Superposition Equivalence

Tianshang Shang[1,2,†], Yifei Wang[1,2,†], Hankun Li[1,2],
Hongwei Du[1,2], Yongheng Li[1,2], Yongda Huang[1,2], Zefeng Li[1,2],
Bonan Zhu[1,2], He Zhang[1,2], Chenglin Liu[1,2], Jiahui Liu[1,2], Ziheng Lu[1,2,3], Xin He[1,2,*]

[1]Beijing Zhongguancun Academy, Beijing 100000, P. R. China
[2]Zhongguancun Institute of Artificial Intelligence, Beijing 100000, P. R. China
[3]Kairos Materials, Beijing 100000, P. R. China
[*]To whom correspondence should be addressed; E-mail: hexin@bza.edu.cn.
[†]These authors contributed equally to this work.

**One-sentence summary.** Charge-measure potentials enforce exact superposition symmetry and generalize to molecules, water, materials, and proteins.

**Abstract. Machine-learned interatomic potentials (MLIPs) usually rely on fixed element labels, cannot enforce invariance under arbitrary nuclear-charge redistribution, and do not expose spatially resolved electrostatic response. We introduce superposition-equivalent MLIPs that treat nuclear charge as a continuous measure, making energies, forces, and probe responses invariant under charge merging, splitting, or insertion by construction. A regularized self-energy and analytic correction keep the energy finite and differentiable, enabling joint supervision of energies, forces, and grid-sampled electrostatic potentials (ESP) from one scalar energy without a separate prediction head. The model predicts ESP and density as probe derivatives, requires no element-specific lookup table, and generalizes across unseen elements and from water clusters to materials and proteins. This enables algebraically consistent, charge-response-aware MLIPs transferable across compositions.**

Machine-learned interatomic potentials (MLIPs) predict energies and forces at a fraction of electronic-structure cost (*1–6*), yet typically encode chemical identity through categorical embeddings or element-indexed parameters while geometry enters through E(3)-equivariant features (*7–13*). The electronic problem itself depends only on the nuclear charge measure $\mu(\boldsymbol{R}) = \sum_i Z_i \delta(\boldsymbol{R} - \boldsymbol{R}_i)$: at fixed electron count $N_e$ and spin multiplicity $2S + 1$ (collectively $\chi$), the ground-state energy and wavefunction are functionals of $\mu$ alone (*14*). Element labels are therefore bookkeeping conventions, and distinct sets of superposed charges generating the same external potential define the same electronic problem. A faithful MLIP should preserve this superposition equivalence (SPE) on the machine-learned interatomic manifold (MLIM) of nuclear charges and coordinates. Within the Born–Oppenheimer framework, nuclear positions and charges alone determine the external potential seen by electrons, so chemical identity is not an independent variable of the target functional.

**Superposition equivalence.** The central idea is to represent a system by its nuclear charge measure rather than by its decomposition into labeled atoms. Two elementary operations leave this measure unchanged: merging or splitting superposed charges and inserting or removing vanishing charges (Fig. 1A). An exact model must be invariant under both operations for every graph and every parameter value, rather than merely on average or through augmented training pairs. This algebraic symmetry is complementary to E(3) equivariance and must therefore be built into the functional form: node features are linear, superposable functionals of the measure, while charge-weighted messages and readouts preserve the same measure dependence (Fig. 1B). Forces and probe responses are then derivatives of a single invariant energy and inherit the symmetry automatically, without element-indexed lookup tables or case-specific rules.

Prior continuous-charge approaches include quantum alchemy, which uses continuous charge perturbations as coordinates for chemical design and response (*15, 16*), and weighted atom-centered symmetry functions (*17*), whose local descriptors do not accommodate decomposition or superposition at a single support. Constant-potential models accept net molecular charge as an input channel but cannot respond to spatially resolved charge distributions (*18*) occupancy-weighted alchemical graphs interpolate discrete elemental states yet remain tied to graph subedge decomposition (*19*). Deep-learned Hamiltonians, electron densities, external-potential operators, and Poisson-coupled neural fields (*20–26*) predict representation-specific quantities; comparing routes requires shared basis discretization and may add SCF overhead. More recently, site-resolved all-electron density foundation models have been developed for large-scale materials (*27*), and machine-learning density models have been extended to proteins (*28*). Charge equilibration and ESP fitting redistribute or extract reduced charges for fixed species (*29–31*). Net-charge channels and fixed-species charge equilibration leave the spatial charge distribution implicit, whereas ESP fitting post-processes a reference field. None enforces SPE for arbitrary nuclear-charge measures or combines it with a self-consistent finite-energy treatment. These approaches provide useful design coordinates, response definitions, or reduced-charge estimators, but each treats either a discrete elemental subspace or a representation-specific quantity; none treats arbitrary spatial superpositions of nuclear charge as a first-class learned variable. Our formulation instead treats nuclear charge $Z_i$ as a continuous input and reduced charge as a learned response, complementing these frameworks.

**Regularized energy for graph-dependent nuclear repulsion.** Enforcing SPE requires revising the standard energy decomposition. The nuclear core repulsion $E_{\mathrm{ncp}} = \sum_{i<j} Z_i Z_j / R_{ij}$ depends on graph connectivity and diverges when charge is split across separated supports. We therefore replace it during training by a finite functional of the nuclear charge measure. Choose a soft radial kernel $f_\kappa(r)$ finite at $r = 0$ and approaching $1/r$ as $r \to \infty$, and define

$$E^{\kappa}_{\text{soft-ncp}}[\mu] = \sum_{i<j} Z_i Z_j f_\kappa(R_{ij}) + \frac{1}{2} f_\kappa(0) \sum_i Z_i^2 \tag{1}$$

with $R_{ij} = |\boldsymbol{R}_i - \boldsymbol{R}_j|$. Then $E^{\kappa}_{\text{tot}}[\mu; \chi] = \mathcal{E}_{\text{el}}[\mu; \chi] + E^{\kappa}_{\text{soft-ncp}}[\mu]$ is finite, invariant under redistribution among superposed supports, and directly trainable; the diagonal term is essential, as an off-diagonal-only expression fails SPE by $Z_i Z_j f_\kappa(0)$ under a split $Z_i = Z_{i1} + Z_{i2}$, while $\Delta E^{\kappa}_{\text{corr}}(G) = E_{\text{ncp}}(G) - E^{\kappa}_{\text{soft-ncp}}[\mu_G]$ restores the physical surface at inference. For the error-function kernel $f_\kappa(r) = \text{erf}(r/\kappa)/r$, with $f_\kappa(0) = 2/(\sqrt{\pi}\kappa)$ and remainder $\text{erfc}(r/\kappa)/r$, the explicit form is in the SI; we use $\kappa = 0.25$ Å (Ewald-type bookkeeping, (*32*)).

**Probe response.** The probe response follows from the same measure (Fig. 1A): inserting a vanishing probe charge and differentiating the energy with respect to its magnitude yields the electrostatic potential and, through Poisson’s equation, the density (Fig. 1B). The charge-weighted architecture enforces SPE intrinsically. Superposed charges may be merged or redistributed along a charge fibre, while a vanishing charge inserted at $\boldsymbol{x}$ defines $\delta\mu(\boldsymbol{y}) = q\delta(\boldsymbol{y} - \boldsymbol{x})$ for a dimensionless positive probe charge $q$. The one-sided derivative gives the electrostatic potential,

$$\varphi(x) = \left(\frac{\partial E_{\text{tot}}(G_{\text{new}}; \chi)}{\partial q}\right)_{q \to 0^+} = \frac{\delta E^{\kappa}_{\text{tot}}[\mu; \chi]}{\delta\mu(\boldsymbol{x})} + \left(\frac{\partial \Delta E^{\kappa}_{\text{corr}}(G_{\text{new}}; \chi)}{\partial q}\right)_{q \to 0^+}. \tag{2}$$

Here $G_{\text{new}} = G \cup \{\boldsymbol{x}_{\text{node}}\}$ and $N_e$ is fixed; the proof is in the SI. Oppositely signed probes near a nucleus act as infinitesimal charge displacements and constrain the Hessian response. The Laplacian of the predicted potential yields the electron density up to the permittivity factor; for comparison, both the predicted and reference densities are convolved with the same Gaussian smoothing kernel (details provided in the SI).

***Differential charge architecture.*** The architecture uses the neighbourhood charge environment $\boldsymbol{\zeta}_i = \boldsymbol{\zeta}(\boldsymbol{R}_i) = \int \mu(\boldsymbol{R}) \boldsymbol{K}(\boldsymbol{R} - \boldsymbol{R}_i) \mathrm{d}^3\boldsymbol{R}$ with smooth kernel $\boldsymbol{K}(\boldsymbol{\Delta}) = \left\{g_n(\Delta) Y_{lm}\left(\hat{\boldsymbol{\Delta}}\right)\right\}_{nlm}$, a shared mapping network (*33*), and a charge-weighted equivariant message-passing backbone (Fig. 1B). Shared maps convert $\boldsymbol{\zeta}_i$ and $\chi$ into element-dependent parameters and are shared across nodes and elements but not across parameter classes, so no categorical element table remains. The mapping network supplies element-dependent coefficients while the radial MLP and linear maps remain shared. Charge-weighted messages and readout preserve SPE and yield $E_{\text{tot}}^{\kappa}$ directly. The smooth kernel includes self contributions, and the measure map is linear in nuclear charge and equivariant under E(3). Because $\Delta E_{\text{corr}}^{\kappa}$ is analytic and evaluated in the same differentiable graph, the full model is differentiable with respect to $\mu$, enabling joint training on energy, forces, and ESP from one scalar energy; no separate prediction head is used. Implementation details and the label-free contrastive variant are in Methods.

The paper is organized as follows. Fig. 1 presents the superposition equivalence principle and model architecture. Fig. 2 tests superposition and geometric limits, Fig. 3 examines water electrostatics and (smoothed) density, and Fig. 4 extends the framework to solid materials and biological environments.

**Validation of the continuous charge representation.** We next test whether the model internalizes SPE rather than merely fitting the reference data. Charge splitting and bond scans probe algebraic and geometric response (Fig. 2), while capacity scaling examines whether model size can compensate for missing structural constraints (Fig. S1).

***Charge splitting and geometric response.*** Fig. 2A divides one nuclear charge between superposed supports for $BH_3$, $CH_4$, $H_2O$, $NH_3$, and HF: SPE stays at the numerical floor, whereas the one-hot control develops a split-dependent error spanning orders of magnitude; the contrastive variant improves but retains a residual and is restricted to integer-element splits for which labels exist. Fig. 2B shows that ESP-free, ESP-supervised SPE and the GCT variant both reproduce the ORCA O–H compression curve, although the ESP-free SPE model predicts a slightly softer response near 0.25 Å; the one-hot model instead flattens under compression. For O–H elongation, the small-cluster training set lacks sufficient dissociation data for the models to reproduce the correct asymptotic plateau. The one-hot model under-predicts this plateau, and strong ESP supervision may fail to restore the proper long-range behavior. Increasing model capacity (SPE with $\varphi$, size4) yields only a modest improvement to a lower plateau. Inclusion of long-range relative-energy terms in the loss enables SPE($\varphi$ + rel) to recover the expected long-range limit. Additional ablations of the ESP supervision window are provided in the SI (Fig. S5). Near-nucleus probes constrain local charge and Hessian response, intermediate-range probes encode bond structure, and long-range probes capture the potential tail. Figure 2C reports few-shot $H_2O$ vibrational frequencies from 1, 4, and 10 training structures against ORCA references. For 10 training structures, SPE with $\varphi$ improves the frequency prediction for all three vibrational modes. For the bending mode specifically, the absolute frequency deviation $|\Delta\nu|$ decreases from 205 $\text{cm}^{-1}$ for the one-hot baseline to 7.1 $\text{cm}^{-1}$ for SPE with $\varphi$. Oppositely signed probes near nuclei act as infinitesimal displacements, explaining how ESP supervision benefits forces and Hessians training. Together these panels separate algebraic invariance on superposed supports from geometric continuity and show that ESP supervision constrains long-range behavior and vibrational structure.

**Applications.** We apply the same continuous-charge architecture to condensed-phase water and to materials and biomolecular systems. Fig. 3 traces a connected observable chain in water from the learned electrostatic potential and (smoothed) normalized density to parity with ORCA references, while Fig. 4 tests transfer to electrides, moiré superlattices, and protein environments. Additional test systems and supporting analyses are reported in the SI.

***Water and electrostatic response.*** The ESP-supervised SPE model is trained on the same water dataset $\mathcal{D}_{\text{water}}$. Figure 3A compares ORCA and SPE surface-potential maps for $H_2O$, $(H_2O)_2$, $H_3O^+$, and $OH^-$. The latter two species are absent from $\mathcal{D}_{\text{water}}$, yet their predicted fields retain the reference spatial structure. Figure 3B compares the corresponding (smoothed) normalized density maps, showing that SPE reproduces the reference results. Figure 3C presents parity plots of the SPE and ORCA potentials for all four systems. These results demonstrate generalization to unseen charged species, while ESP supervision constrains both the electrostatic field and the (smoothed) normalized density derived from it. Without ESP supervision, SPE may fail to recover this spatial information (Fig. S2).

***Materials and biological environments.*** In Na–hP4, excess electrons occupy interstitial cavities rather than atomic sites (*34*), producing a spatially localized (smoothed) density that is not tied to individual nuclei. The interstitial cavity therefore provides a direct probe of the local electrostatic field, and SPE reproduces this field at 190 GPa without element-indexed lookup (Fig. 4A). The same representation resolves long-wavelength electrostatic-potential modulation in twisted h-BN moiré superlattices (*35*), demonstrating spatial sensitivity in large periodic cells with heterogeneous charge environments (Fig. 4B). For biological systems, SPE reproduces the QM/MM electrostatic field around the T4L cavity (*36*), establishing transfer to flexible biomolecular environments (Fig. 4C). In KcsA, the model resolves the electrostatic environment along the ion-conduction pathway (*37*), including contributions from the protein, lipids, and $K^+$ ions (Fig. 4D). Together, these results show that the continuous charge-measure representation remains applicable to flexible cavities, ion channels, and heterogeneous biological electrostatic environments. Additional benchmarks are provided in the SI (Fig. S9). Large-scale transfer-system details are summarized in Table S3.

**Geometry and elemental generalization.** The mass-weighted Hessian analysis in Fig. 2C (*38*) demonstrates that SPE benefits learning of geometric derivatives. We next tested whether this representation generalizes to unseen elements and charge environments. Although trained only on $\mathcal{D}_{\text{water}}$, the SPE model predicts the ESP of $NH_3$ with $R^2 = 0.99716$ and reproduces its smoothed normalized density map (Fig. S3, A and B). The SPE model also tracks the electrostatic potential of the ammoniated-electron cluster $e(\mathrm{NH}_3)_{12}^{-}$ (Fig. S3, C and D): the in-plane $\Delta\varphi$ map and cavity-centred profile agree with the ORCA reference. Additional probe scans for the water-trained and broadly trained models are provided in Figs. S4–S8; the broadly trained model remains consistent with the water-trained model on the water geometry scan and approaches the physical limit more closely. For the elemental holdout, all N-containing structures were excluded from $\mathcal{D}_{15\text{k}}$, yielding the N-free training set $\mathcal{D}_{15\text{k-noN}}$. The N-free SPE(with $\varphi$) model reaches 206 meV $\text{atom}^{-1}$ energy MAE and 278 meV $\text{Å}^{-1}$ force MAE on the N-containing evaluation set (allN), compared with 1209 meV $\text{atom}^{-1}$ and 483 meV $\text{Å}^{-1}$ for the N-free one-hot baseline (Fig. S2, A and B). Despite the absence of nitrogen from training, the N-free model retains substantially lower energy error than the N-free one-hot baseline, while its force error remains larger than that of the N-trained model. Together with the vibrational-frequency results, these findings indicate that the continuous charge representation preserves geometric and chemical sensitivity for unseen elements and out-of-distribution geometries.

**Discussion.** The electronic problem is governed by a nuclear charge measure; element labels are bookkeeping, while charge fibres, E(3) action, and probe response follow from the measure. A complete soft-Coulomb reassembly turns this symmetry into a finite energy that a network can reproduce exactly. The neighbourhood charge environment bridges this structure to an architecture: a shared local field gives superposed constituents one intensive state, mapping networks generate nonlinear parameters, and charge-weighted message passing and readout preserve SPE without changing the backbone tensor algebra. The NCE and mapping networks are a practical realization rather than a unique one. The constraint is parameter-agnostic, requires no element-specific retraining for new compositions, and supports retrofitting or native architectures. The construction is exact within a pair-plus-node ansatz and extends naturally to other finite functionals of the measure.

The experiments establish the present scope. Capacity improves training and validation metrics yet does not remove charge-dependent errors, indicating a missing inductive bias rather than insufficient size. ESP supervision supplies an essential charge-response constraint and exposes extrapolation failures hidden by aggregate metrics; few-shot frequency recovery and unseen-element transfer support improved geometric and chemical generalization. However, a strictly local energy gives remote probes only an environment-independent response; the analytic nuclear field restores the nuclear tail but not missing nonlocal electronic response. A measure-based long-range term with consistent populations, spin, and periodic boundary conditions is required (*30, 39*). Smoothed density remains a diagnostic until compared with an independent 3D reference; the fitted potential is representation-dependent, and dielectric response requires a reconciled sampling window and fluctuation estimator (*40*). Future benchmarks should therefore be charge-stratified, basis-aware, and probe-resolved; recent redundancy analyses motivate node-aggregated response (*41*). These results also motivate reporting charge response and geometry jointly rather than energy and force alone, and a complete-basis-set comparison is the appropriate stress test for representation generalisation. The measure-based descriptor provides a compact interface between electronic-structure data and equivariant interatomic models. More broadly, the charge measure offers a route toward machine-learned potentials that preserve algebraic equivalence, geometric continuity, and physically meaningful response without sacrificing compatibility with established neural architectures.

**Methods.** Symbols and equations follow the main text; derivations, channel definitions, and implementation checks are in the SI.

***Charge environment and MPNN backbone.*** The NCE is evaluated as a finite sum over graph nodes, including self terms. Each channel consists of a Gaussian with a fixed width and a smooth envelope normalized to unity at zero displacement; the 16 widths are logarithmically spaced between 0.3 and 6.0 Å. The channels can be mixed by a learned $16 \times 16$ matrix, although this matrix is frozen by default. Sender charges weight message aggregation and normalizer accumulation, with one zero-displacement kernel for self and superposed mutual terms. The backbone follows a MACE-style higher-order equivariant MPNN (*5, 42*): radial basis functions (RBFs) and spherical harmonics define the edge features, weighted tensor products and symmetric contractions construct the messages, and residual selectors update the invariant features. Mapping networks transform the NCE field into chemical representations and generate residual selectors, contraction weights, and reference energies (*33*). The entire architecture is therefore element-agnostic: elemental information enters only through the nuclear charge measure, rather than through element-specific embeddings or parameters. A Q/S adjoint embedding $\Delta\zeta_{i,n00}^{\mathrm{Q/S}} = \sum_{n'} \left( Q W_{nn'}^{(Q)} \mathrm{onehot}_{n'}(Q) + S W_{nn'}^{(S)} \mathrm{onehot}_{n'}(S) \right)$ is applied before message passing (*39*). For $Q = 0$ and $S = 0$ (neural charge and siglets), $\Delta\zeta_{i,n00}^{\mathrm{Q/S}} = 0$, so it contributes no additional input to the network.

***Joint training and graph-contrastive variant.*** Forces, ESP, and derived densities follow from differentiating the energetic manifold through the full network (including the analytical correction), not a detached readout head. The objective loss function combines per-atom energy, per-component force, and weighted ESP terms; electrostatic potential offsets and fixed-$N_e$ probe conventions are recorded separately. A label-free graph-contrastive training (GCT) variant for one-hot architecture adds split–merge energy and per-unit-charge force consistency on paired views to loss without ESP supervision; our default SPE model requires no penalty (because it satisfies SPE exactly). Loss weights, grid-range ablations, and some other comparison arms are in the SI.

***Datasets and training settings.*** The scaling experiments in Fig. S1 were performed on $\mathcal{D}_{\mathrm{water}}$ and $\mathcal{D}_{\mathrm{15k}}$ ($Z \leq 36$), which were used to compare the size1–size4 configurations listed in Table S1. The $\mathcal{D}_{\mathrm{water}}$ dataset comprises charge- and spin-labeled water structures generated in this work. The $\mathcal{D}_{\mathrm{15k}}$ and $\mathcal{D}_{\mathrm{200k}}$ subsets of OMol25 contain progressively larger collections of charge- and spin-labeled atomic structures, with $\mathcal{D}_{\mathrm{15k}}$ predominantly comprising small clusters and $\mathcal{D}_{\mathrm{200k}}$ including a larger fraction of extended clusters. For the elemental holdout, all N-containing structures were excluded from the $\mathcal{D}_{\mathrm{15k}}$ training set to form $\mathcal{D}_{\text{15k-noN}}$, and performance was evaluated on the N-containing evaluation set. Reference energies, forces, electrostatic potentials, and electron densities were calculated at the same $\omega$B97M-V/def2-TZVPD level (*43–46*). Predicted electrostatic potential grids were aligned to the ORCA references using a single constant offset. For ESP-supervised structures, 30 grid points were sampled per atom by default. The few-shot vibrational tests used $n = 1$, 4, and 10 geometries, with 8,000 ESP grid points sampled per atom; during each epoch, 150 grid points per atom were randomly selected for training. The size1, size2, size3, and size4 models contain 0.29M, 0.59M, 8.8M, and 30M parameters, respectively. Detailed dataset descriptions and structure-level training/validation/test splits are provided in SI S2 (Datasets and splits; Table S2). All models were trained using an energy–force Huber loss with $\kappa = 0.25$ Å, charge and spin conditioning, a cutoff radius of $r_{\mathrm{max}} = 6$ Å, and random seed 42. The default loss weights were $w_E : w_F : w_\varphi = 1 : 10 : 1$; where specified, alternative values of $w_\varphi$ were used. ESP supervision was introduced after a 20-epoch energy-only warm-up, and the best-validation checkpoint was selected within 500 epochs by minimizing the validation score $E_{\mathrm{MAE}} + F_{\mathrm{MAE}}$; schedule details are provided in SI S2. Smoothed normalized densities (denoted $\rho_{\mathrm{norm}}$ in the maps) in Fig. 3 were obtained as $\rho_\sigma = -1/\varepsilon \nabla^2 (G_\sigma * \varphi_{\text{tot}})$, where $G_\sigma$ is a Gaussian convolution kernel with width $\sigma = 1.2$ Å (SI).

***Application protocols.*** Cell, trajectory, electrostatic-fit, QM/MM, and channel-benchmark settings are provided in SI S4. No application-specific parameters were introduced, and convergence and decomposition-invariance checks accompany each benchmark.

**Acknowledgments.** We gratefully acknowledge funding support from the Zhongguancun Academy Project Fund (XTS100136) and support from Beijing Zhongguancun Academy (ZGCA) and Zhongguancun Institute of Artificial Intelligence (ZGCI).

**Data and code availability.** The datasets and analysis code supporting this study will be publicly released upon publication of this paper.

# Figure legends

**Fig. 1.** *Superposition equivalence and NCE-conditioned architecture.* (*A*) Superposed charges may be split, merged, redistributed, or augmented by vanishing charges without changing the nuclear charge measure or the finite energy. (*B*) The neighbourhood charge environment (NCE) feeds shared mapping networks and a charge-weighted equivariant message-passing neural-network (MPNN); the resulting finite energy is corrected by $\Delta E_{\mathrm{corr}}^{\kappa}$, and the probe derivative yields the electrostatic potential and smoothed charge density.

**Fig. 2.** *Charge-splitting and geometric limits.* (*A*) Split-charge residual for $BH_3$, $CH_4$, $NH_3$, $H_2O$, and HF across one-hot, GCT, and SPE(no $\varphi$) arms. (*B*) O–H compression and elongation curves of $H_2O$ against ORCA for the one-hot, GCT, SPE(no $\varphi$), SPE(with $\varphi$), SPE(with $\varphi$ size4), and SPE(with $\varphi$ + rel) models. SPE(with $\varphi$ + rel) recovers the expected long-range limit; increasing model capacity alone (SPE with $\varphi$, size4) yields only a modest improvement to a lower plateau. (*C*) Few-shot $H_2O$ vibrational frequencies for 1, 4, and 10 training structures comparing one-hot and SPE(with $\varphi$) with ORCA reference frequencies; markers show $|\Delta\nu|$.

**Fig. 3.** *Water electrostatic response, smoothed normalized density, and ESP parity.* (*A*) Surface-potential maps for $H_2O$, $(H_2O)_2$, $H_3O^+$, and $OH^-$ comparing ORCA and SPE(with $\varphi$). (*B*) Smoothed normalized density maps ($\rho_{\mathrm{norm}}$; units $\mathrm{Å}^{-2}$) for the same systems. (*C*) Parity plots of SPE versus ORCA potentials for the four systems.

**Fig. 4.** *Transfer to solid materials and biological environments.* (*A*) ESP contours of Na–hP4 at 190 GPa, comparing DFT (PBE) and SPE, with $Na^+$ and $2c$ site ($e^-$) sites marked and regions within 1 Å of nuclei masked. (*B*) ESP contour of the twisted h-BN moiré superlattice (5.086 °, period 28.2 Å). (*C*) ESP contours of the T4 lysozyme (T4L) cavity, comparing QM/MM ($\omega$ B97M-V/def2-TZVPD, $r_{\mathrm{qm}} = 6.5$ Å) and SPE. (*D*) ESP contour of the KcsA channel, including DPPC lipids, protein, and $K^+$ ions. All SPE results shown here were trained on $\mathcal{D}_{15\mathrm{k}}$.

# Fig. 1

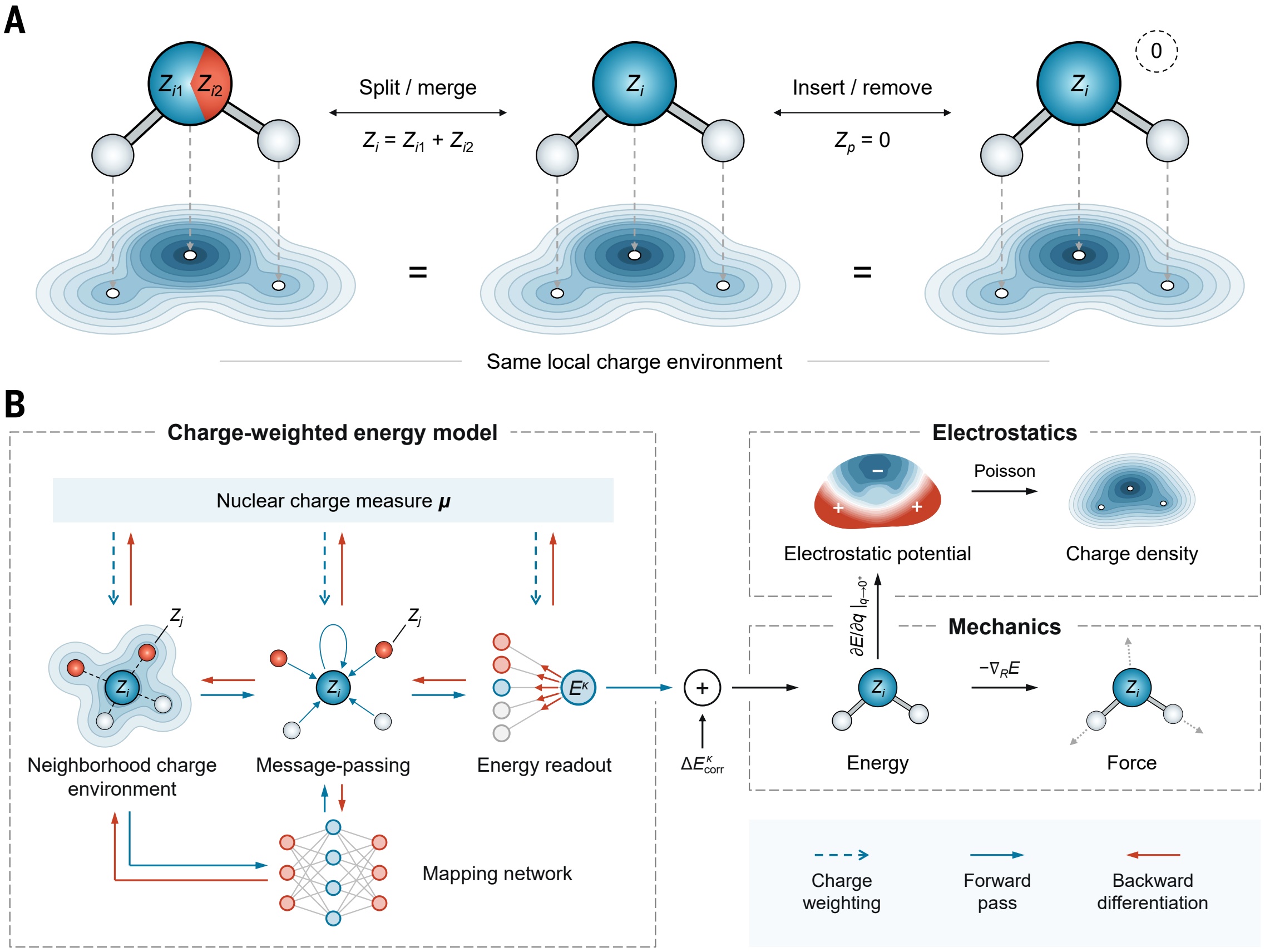

A
$Z_{i1}$
$Z_{i2}$
Split / merge
$Z_i = Z_{i1} + Z_{i2}$
$Z_i$
Insert / remove
$Z_p = 0$
$Z_i$
0
=
=
Same local charge environment
B
Charge-weighted energy model
Nuclear charge measure $\boldsymbol{\mu}$
$Z_j$
$Z_i$
Neighborhood charge environment
$Z_j$
$Z_i$
Message-passing
$E^{\kappa}$
Energy readout
Mapping network
+
$\Delta E^{\kappa}_{\mathrm{corr}}$
Electrostatics
−
+
+
Electrostatic potential
Poisson
Charge density
$\partial E/\partial q\,|_{q \to 0^+}$
Mechanics
$Z_i$
Energy
$-\nabla_R E$
$Z_i$
Force
Charge weighting
Forward pass
Backward differentiation

# Fig. 2

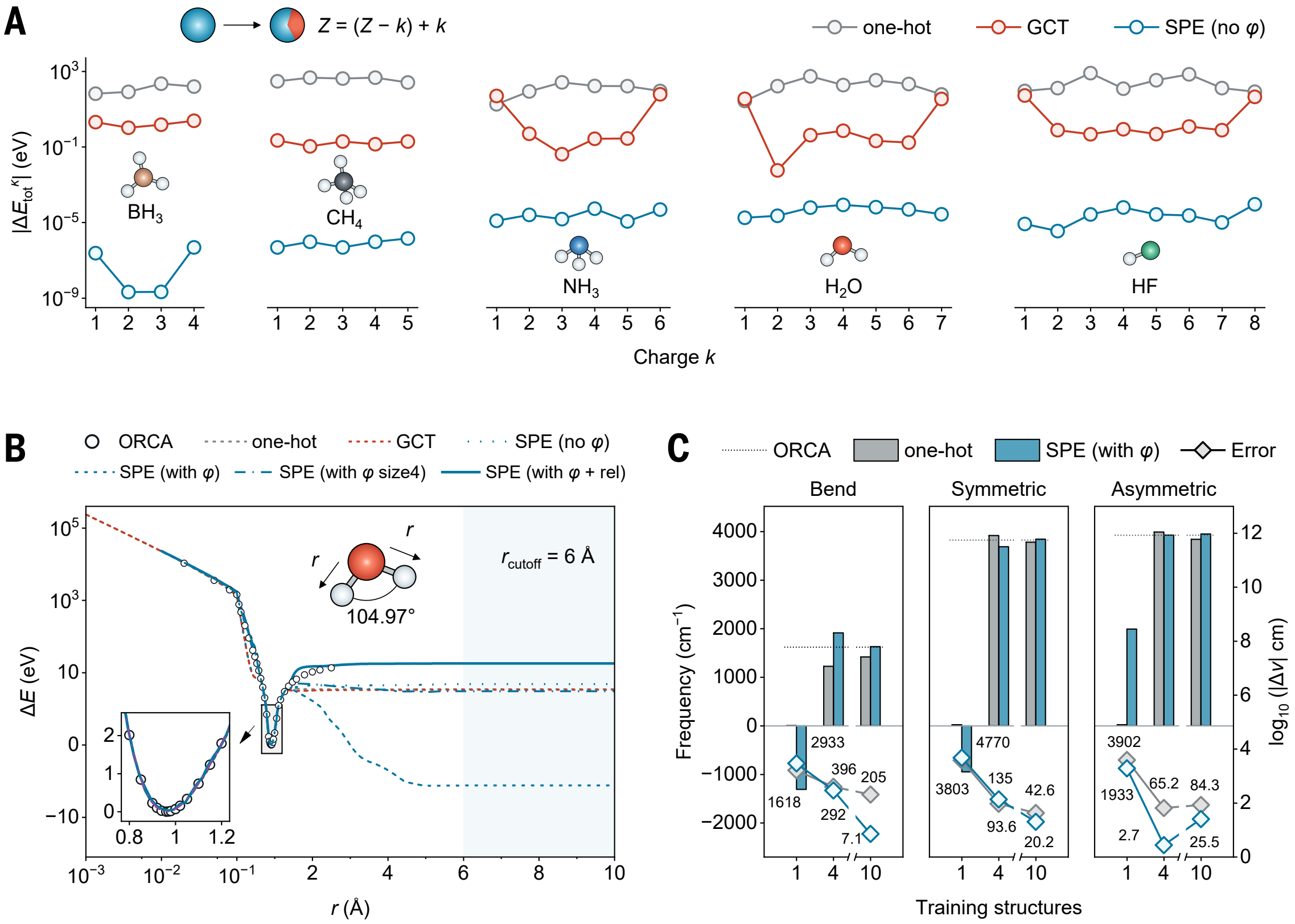

A
$Z = (Z - k) + k$
one-hot
GCT
SPE (no $\varphi$)
$|\Delta E_{tot}^{\kappa}|$ (eV)
$10^3$
$10^{-1}$
$10^{-5}$
$10^{-9}$
$BH_3$
1 2 3 4
$CH_4$
1 2 3 4 5
$NH_3$
1 2 3 4 5 6
$H_2O$
1 2 3 4 5 6 7
HF
1 2 3 4 5 6 7 8
Charge $k$
B
ORCA
one-hot
GCT
SPE (no $\varphi$)
SPE (with $\varphi$)
SPE (with $\varphi$ size4)
SPE (with $\varphi$ + rel)
$\Delta E$ (eV)
$10^5$
$10^3$
10
0
−10
$r$
$r$
104.97°
$r_{cutoff}$ = 6 Å
2
1
0
0.8 1 1.2
$10^{-3}$ $10^{-2}$ $10^{-1}$ 2 4 6 8 10
$r$ (Å)
C
ORCA
one-hot
SPE (with $\varphi$)
Error
Bend
Symmetric
Asymmetric
Frequency ($cm^{-1}$)
4000
3000
2000
1000
0
−1000
−2000
2933
396
205
1618
292
7.1
4770
135
42.6
3803
93.6
20.2
3902
65.2
84.3
1933
2.7
25.5
12
10
8
6
4
2
0
$\log_{10}$ ($|\Delta \nu|$ cm)
1 4 10
1 4 10
1 4 10
Training structures

# Fig. 3

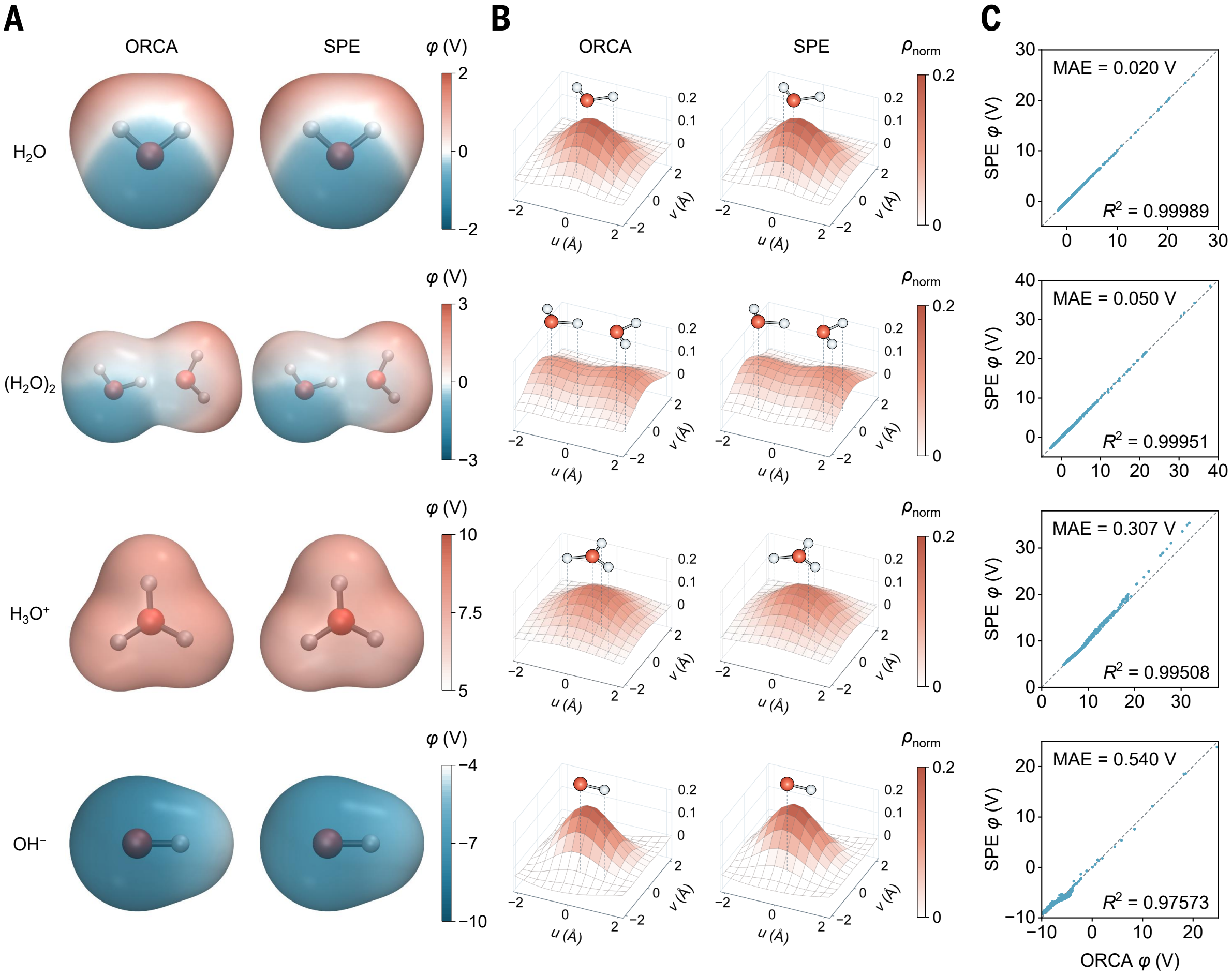

A
ORCA
SPE
$H_2O$
$(H_2O)_2$
$H_3O^+$
$OH^-$
$\varphi$ (V)
2
0
−2
$\varphi$ (V)
3
0
−3
$\varphi$ (V)
10
7.5
5
$\varphi$ (V)
−4
−7
−10
B
ORCA
SPE
$u$ (Å)
$v$ (Å)
−2
0
2
0
0.1
0.2
$\rho_{norm}$
0.2
0
C
SPE $\varphi$ (V)
ORCA $\varphi$ (V)
MAE = 0.020 V
$R^2$ = 0.99989
0 10 20 30
MAE = 0.050 V
$R^2$ = 0.99951
0 10 20 30 40
MAE = 0.307 V
$R^2$ = 0.99508
0 10 20 30
MAE = 0.540 V
$R^2$ = 0.97573
−10 0 10 20

# Fig. 4

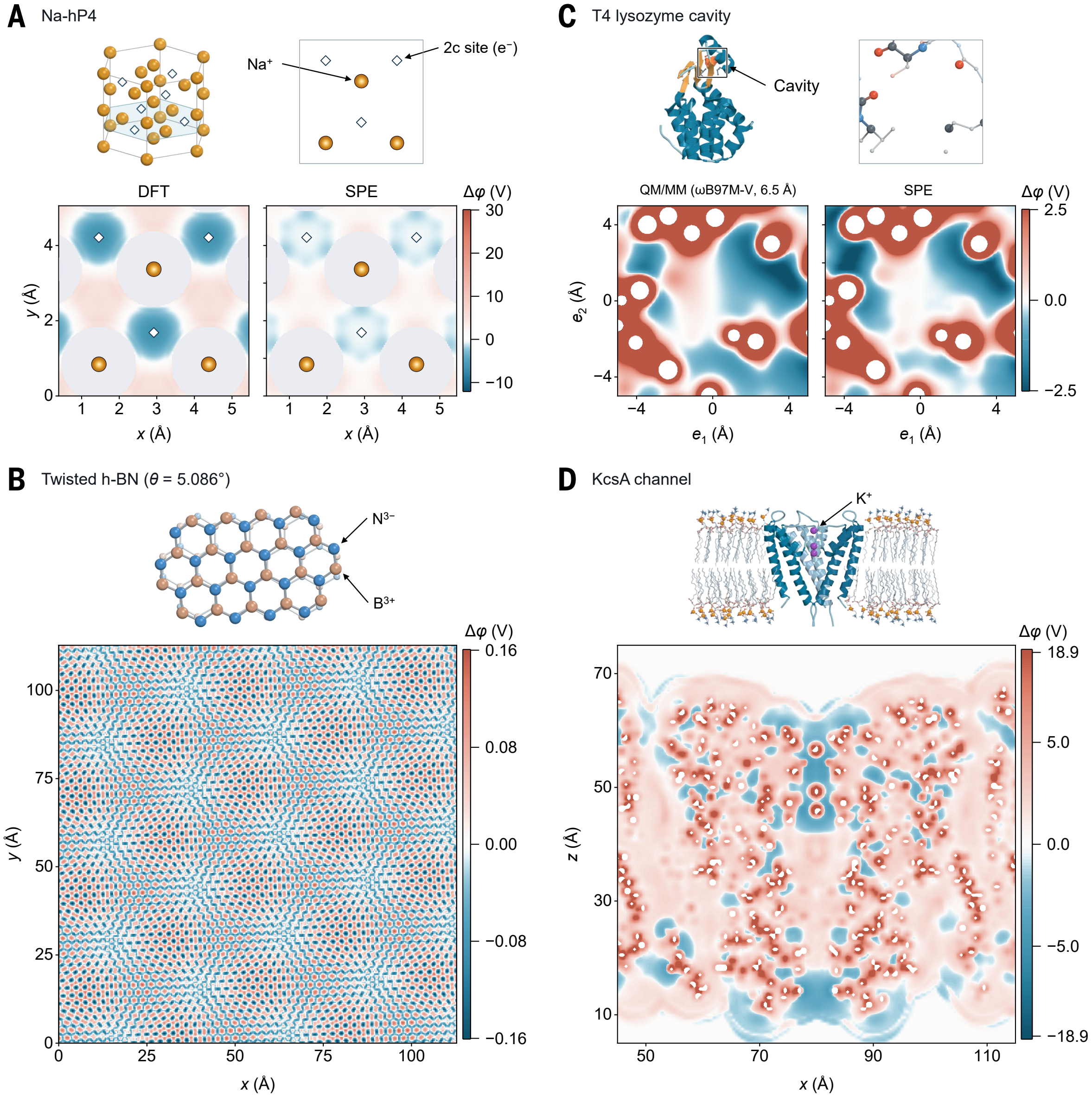

A Na-hP4
$Na^+$
2c site ($e^-$)
DFT
SPE
$\Delta\varphi$ (V)
30
20
10
0
−10
$y$ (Å)
4
2
0
1 2 3 4 5
$x$ (Å)
1 2 3 4 5
$x$ (Å)
B Twisted h-BN ($\theta$ = 5.086°)
$N^{3-}$
$B^{3+}$
$\Delta\varphi$ (V)
0.16
0.08
0.00
−0.08
−0.16
$y$ (Å)
100
75
50
25
0
0 25 50 75 100
$x$ (Å)
C T4 lysozyme cavity
Cavity
QM/MM (ωB97M-V, 6.5 Å)
SPE
$\Delta\varphi$ (V)
2.5
0.0
−2.5
$e_2$ (Å)
4
0
−4
−4 0 4
$e_1$ (Å)
−4 0 4
$e_1$ (Å)
D KcsA channel
$K^+$
$\Delta\varphi$ (V)
18.9
5.0
0.0
−5.0
−18.9
$z$ (Å)
70
50
30
10
50 70 90 110
$x$ (Å)

# Supplementary Information

## S1. Supplementary derivations and implementation details

### Soft-Coulomb kernel

For the error-function kernel $f_\kappa(r) = \operatorname{erf}(r/\kappa)/r$, with $f_\kappa(0) = 2/(\sqrt{\pi}\kappa)$, the physical correction is the complementary-error remainder $\sum_{i<j} Z_i Z_j \operatorname{erfc}(R_{ij}/\kappa)/R_{ij} - \pi^{-1/2}\kappa^{-1}\sum_i Z_i^2$; the same splitting and self-energy bookkeeping appears in Ewald-type electrostatics (*32*). The continuous-measure form of the resummation is

$$
\begin{aligned}
E_{\text{soft-ncp}}^{\kappa}[\mu] &= \frac{1}{2} \iint f_\kappa(|\boldsymbol{R} - \boldsymbol{R}'|)\mu(\boldsymbol{R})\mu(\boldsymbol{R}')\, \mathrm{d}\boldsymbol{R}\, \mathrm{d}\boldsymbol{R}' \\
&= \sum_{i<j} Z_i Z_j f_\kappa(R_{ij}) + \frac{1}{2} f_\kappa(0) \sum_i Z_i^2,
\end{aligned}
$$

which reduces to the discrete sum used in the main text. The explicit analytic restoration is

$$
\begin{aligned}
\Delta E_{\text{corr}}^{\kappa}(G) &= \sum_{i<j} Z_i Z_j \left[ \frac{1}{R_{ij}} - f_\kappa(R_{ij}) \right] - \frac{1}{2} f_\kappa(0) \sum_i Z_i^2 \\
&= \sum_{i<j} Z_i Z_j \frac{\operatorname{erfc}(R_{ij}/\kappa)}{R_{ij}} - \frac{1}{\sqrt{\pi}\kappa} \sum_i Z_i^2.
\end{aligned}
$$

Because $E_{\text{soft-ncp}}^{\kappa}$ is a double integral over $\mu$, merging or splitting superposed charges leaves it unchanged; the diagonal term restores the quadratic self contribution of the merged charge and the analytic correction restores the physical Coulomb energy at distinct positions.

### Probe response

At fixed electron number, a dimensionless positive probe charge $q$ at $\boldsymbol{x}$ gives the electrostatic potential

$$
\varphi(x) = \left( \frac{\partial \mathcal{A}}{\partial q} \right)_{q \to 0^+} = \int \frac{\mu(\boldsymbol{R}) \mathrm{d}\boldsymbol{R}}{|\boldsymbol{x} - \boldsymbol{R}|} - \int \frac{n_e(\boldsymbol{r})\, \mathrm{d}\boldsymbol{r}}{|\boldsymbol{x} - \boldsymbol{r}|},
$$

where the first integral is the nuclear contribution and $n_e$ is the ground-state density.

**Proof.** For fixed $N_e$, define $v_q(\boldsymbol{r}) = -\int \frac{\mu(\boldsymbol{R})\mathrm{d}\boldsymbol{R}}{|\boldsymbol{r}-\boldsymbol{R}|} - \frac{q}{|\boldsymbol{r}-\boldsymbol{x}|}$, and let $n_q$ be the density minimizing $\mathcal{F}[\rho] + \int v_q \rho \mathrm{d}\boldsymbol{r}$ subject to $\int \rho \mathrm{d}\boldsymbol{r} = N_e$. Stationarity gives $\delta\mathcal{F}/\delta\rho + v_q = \mu_e$. Because $\int n_q d^3\boldsymbol{r} = N_e$ is independent of $q$, differentiating $\mathcal{E}_{\mathrm{el}}[v_q] = \mathcal{F}[n_q] + \int v_q n_q \mathrm{d}\boldsymbol{r}$ cancels the density-response term and yields $\partial_q \mathcal{E}_{\mathrm{el}} = \int (\partial_q v_q) n_q \mathrm{d}\boldsymbol{r}$. With $\mathcal{A}(q, \boldsymbol{x}) = \mathcal{E}_{\mathrm{el}}[v_q] + q \int \frac{\mu(\boldsymbol{R})\mathrm{d}\boldsymbol{R}}{|\boldsymbol{x}-\boldsymbol{R}|}$ and $\partial_q v_q = -\frac{1}{|\boldsymbol{r}-\boldsymbol{x}|}$, adding the derivative of the probe–nuclear term gives the displayed identity as $q \to 0^+$. For degenerate states, a selected differentiable branch with a common limiting density is used; otherwise, the derivative is understood as a one-sided derivative. This follows from the Hellmann–Feynman envelope theorem (*47*).

### Smoothed density

The density diagnostic used for the maps in the main text (denoted $\rho_{\mathrm{norm}}$ in the figure panels) is a smoothed normalized density rather than an independently validated electron-number density. It is evaluated from the predicted electrostatic potential as $\rho_\sigma = -\frac{1}{\varepsilon}\nabla^2(G_\sigma * \varphi)$ where $G_\sigma$ is a normalized Gaussian convolution kernel with width $\sigma = 1.2$ Å,

$$G_\sigma(\boldsymbol{r}) = (2\pi\sigma^2)^{-\frac{3}{2}} \exp(-|\boldsymbol{r}|^2/(2\sigma^2)).$$

The convolution is applied in three dimensions before taking the Laplacian; $\varepsilon$ denotes the electrostatic permittivity factor associated with the chosen potential and density units. Model and reference density maps use the same smoothing convention, which may yield very small negative values in the smoothed density.

### NCE channel basis and self terms

Each channel consists of a Gaussian with a learnable width multiplied by a smooth envelope that is normalized to unity at zero displacement and vanishes at the cutoff of 6.0 Å. In the default configuration, 16 channels are used with logarithmically spaced widths ranging from 0.3 to 6.0 Å. The corresponding continuous field is $\boldsymbol{\zeta}(\boldsymbol{x}) = \int \boldsymbol{K}(\boldsymbol{x} - \boldsymbol{y}) \, \mathrm{d}\mu(\boldsymbol{y})$, and its discrete node values $\boldsymbol{\zeta}_{i,nlm}$, where $i$ denotes the node index, are used in the main text with the self-term $j = i$ included. A learned mixing matrix $W_{nn'}$ may combine the channels, but it is frozen during training by default. As a replacement for one-hot encoding of the atomic number, the default initial embedding is constructed with $l_{\text{max}} = 0$; for the higher-order variant, we use $l_{\text{max}} = 1$. Because the mapping is linear in the charge measure, superposed constituents and their merged counterpart produce the same field. For an isolated node, this reduces to $\boldsymbol{\zeta}_i = Z_i \boldsymbol{K}(0)$. In an additional test, two initial LODE bases (*48*) are included with a cutoff radius of 12 Å, increasing the number of channels to 18.

## Message passing, readout and mapping networks

Messages are weighted by the sender charge $Z_j$, and the normaliser accumulates the same weights, so a superposed group delivers its summed charge to every receiver. Self and superposed mutual terms share one zero-displacement kernel, making the superposed limit a single well-defined expression. The readout is likewise charge-weighted, $\mathcal{E}_{\text{model}} = \sum_i Z_i \varepsilon_\theta(\boldsymbol{h}_i; \chi)$, with a small network $e_\theta(\boldsymbol{\zeta}_i; \chi)$ supplying the atomic reference. Element-indexed parameters are regenerated rather than looked up. For each parameter class $\lambda$ — node embedding, residual selector, symmetric-contraction weights and atomic reference energies in a MACE backbone — a mapping network evaluates (Fig. 1B) $W_i^{(\lambda)} = \mathcal{N}_{\theta_\lambda}^{(\lambda)}(\boldsymbol{\zeta}_i; \chi)$, shared across nodes and elements but not across classes (*33*). Because $\boldsymbol{\zeta}_i$ and $\chi$ are invariant under splitting and merging, so are the generated parameters, and the equivariant tensor algebra of the backbone is untouched (*42*). The superposition identity therefore holds for *every* parameter value; a fixed elemental block, in contrast, is not the stated map. Graph contrastive training on split-merge pairs penalises mismatches only on sampled graph pairs, whereas the architectural identity holds on every graph.

## Charge and geometric derivative identities

Define the per-unit-charge force $\tilde{\boldsymbol{F}}_i = Z_i^{-1} \boldsymbol{F}_i$. When the relevant derivatives exist, superposed charges satisfy $\tilde{\boldsymbol{F}}_i = \tilde{\boldsymbol{F}}_\star$ for their merged counterpart, while the probe response in Eq. (2) gives the ESP. Dipolar arrangements of opposite probe charges near a nucleus act as infinitesimal displacements, so ESP supervision constrains forces and Hessians; finite probe extents encode higher-order geometric response.

### Adjoint embedding and reference freedoms

The electronic state enters through an adjoint embedding: net charge $C$ and spin multiplicity $2S + 1$ are encoded by two-layer perceptrons with 16-dimensional hidden layers, then combined and projected by a $16 \times 16$ matrix into a single vector broadcast to every node, which fixes the electronic state without altering the backbone. Two reference freedoms survive the construction and must be declared: adding a constant to the energy shifts the probe potential by a constant, and a term linear in total charge shifts it by a fixed amount everywhere. Both preserve equivalence, so an isolated-system comparison fixes the physical reference only when the asymptotic behaviour of the model is correct.

### Graph construction

The identity also constrains graph construction. A bounded energy does not imply a smooth superposed limit: for $\ell > 0$, a spherical harmonic has no direction-independent limit at zero separation, and assigning zero there does not restore continuity; regular solid harmonics multiplied by smooth radial functions do. Superposed nodes must be kept distinct with their charges, self and mutual terms must share one kernel, and unweighted neighbour counting, zero-length edge pruning or atom-index subtraction break the local-field condition; arbitrary short-range cutoff smoothing should likewise be avoided.

### Model configurations

The model configurations are summarized in Table S1. The four variants differ primarily in their interaction depth, hidden and edge irreducible representations, radial-network width, and tensor-product correlation order. All configurations use a cutoff radius of 6.0 Å and 20 neighbor-averaging channels. The radial basis functions are expanded through the listed MLP widths, while the correlation entries specify the higher-order tensor-product path. The hidden and edge representations are written as $m \times ls$, where $l$ is the angular momentum and $s$ denotes parity. The default size3 model uses two interaction layers, $512 \times 0e + 512 \times 1o$ hidden features, and $128 \times 0e + 128 \times 1o$ edge features, whereas the larger configuration increases both the layer count and the representation capacity.

| Configuration | Hidden irreps | Edge irreps | Layers | Radial MLP | Correlation | Parameters |
| --- | --- | --- | --- | --- | --- | --- |
| size1 | $128 \times 0e + 128 \times 1o$ | $64 \times 0e + 64 \times 1o$ | 1 | $[32, 32]$ | $[2]$ | 294,469 |
| size2 | $128 \times 0e + 128 \times 1o$ | $64 \times 0e + 64 \times 1o$ | 2 | $[32, 32]$ | $[2, 2]$ | 593,416 |
| size3 (default) | $512 \times 0e + 512 \times 1o$ | $128 \times 0e + 128 \times 1o$ | 2 | $[64, 64, 64]$ | $[3, 3]$ | 8,774,088 |
| size4 | $768 \times 0e + 768 \times 1o + 768 \times 2e$ | $128 \times 0e + 128 \times 1o + 128 \times 2e$ | 3 | $[96, 96, 96]$ | $[3, 3, 3]$ | 30,233,579 |

Table S1: Model configurations. Parameter counts correspond to the current implementation and include all trainable parameters.

### Implementation checks

The finite-energy implementation was validated against five invariants: split residual ($\Delta_{\text{sp}} = 0$ for every represented measure), endpoint and continuity ($\Delta_{\text{sp}}(\alpha, 0, \boldsymbol{u}) = 0$ in the directional finite-separation limit), zero-charge probe (the one-sided derivative equals the ESP), derivative consistency (force differentiation and spectator/superposed force sums), and nuclear assembly (soft pair plus diagonal self plus $E_{\text{ncp}}$ plus $\Delta E_{\text{corr}}$, which restores the physical PES). Numerical residuals, finite-difference step sizes, and acceptance thresholds were obtained from the campaign records. The energy, force, and Hessian composability gates were $10^{-7}$ eV, $10^{-6}$ eV Å$^{-1}$, and $10^{-5}$ eV Å$^{-2}$, respectively. The endpoint/continuity sweep used separations $\delta = 0$, $1 \times 10^{-4}$, $2 \times 10^{-4}$, $5 \times 10^{-4}$, and $1 \times 10^{-3}$ Å and fitted the quadratic term, yielding an exact coincident-split discrepancy of $4.55 \times 10^{-13}$ eV for $H_2O$ (computed as zero for $NH_3$ and $CH_4$). A two-point near-coincident limit, $\Delta(E - V_{\text{NN}})/\Delta V_{\text{NN}}$, was $-0.99998$ for $H_2$ and LiH and $-0.99997$ for $CH_4$, approaching the target value of $0$ for the finite electronic limit and $1$ for the physical total energy. The zero-charge insertion changed the energy by at most $\sim 10^{-13}$ eV (plotted range: $0$–$7 \times 10^{-13}$ eV), with exact zeros retained. The finite-difference force and Hessian residuals were at the $10^{-10}$–$10^{-12}$ eV $Å^{-1}$ level (Hessian pullback: $10^{-9}$ eV $Å^{-2}$), and the nuclear-assembly residual $E_{\mathrm{ncp}} - E_{\text{soft-ncp}}^{\kappa} + \Delta E_{\mathrm{corr}}^{\kappa}$ was reported componentwise.

## S2. Joint-training protocols and comparison arms

Energies, forces and ESP are three derivatives of one scalar and can be supervised jointly. Positional derivatives give forces, the probe derivative in Eq. (2) gives the ESP, and the two are tied by a mixed derivative identity, $\left(\partial_q \boldsymbol{F}_i\right)_{q \to 0^+} = -\nabla_{\boldsymbol{R}_i} \tilde{\varphi}(\boldsymbol{x})$, which holds when the mixed charge-position derivatives extend continuously to the zero-probe boundary. For each structure $s$, the weighted objective combines per-atom energy, per-component force and grid-point potential terms,

$$\mathcal{L}_\theta = \frac{1}{M} \sum_{s=1}^{M} [w_E \ell_E(\Delta E_s / N_s) + \frac{w_F}{3N_s} \sum_{i,\alpha} \ell_F(F_{si\alpha}) + w_\varphi \sum_{p \in \mathcal{G}_s} \omega_{sp} \ell_\varphi\left(\Delta\varphi_{sp}\right),$$

applying the analytic restoration consistently to all three terms; structures without ESP labels contribute only the available terms. Two conventions are required because SPE fixes neither the electron count nor the potential offset: the probe path preserves the electron number (*49*), and the reference offset of the potential is reported separately from its spatial shape, since a constant added to the potential shifts it everywhere without changing its gradient. ESP labels provide response derivatives at a vanishing probe charge, supplying spatial information that energies and forces sampled at integer-charge configurations cannot determine.

Grid-range ablations restrict potential supervision to near-nucleus, intermediate, or long-range probes, which respectively sample the local charge and Hessian-like response, the bonding region, and the long-range tail of the potential-energy surface. To isolate this constraint, four model arms are evaluated: categorical charge, continuous charge without exact equivalence, continuous charge with a split-consistency penalty, and NCE. Each arm is trained with and without the potential term at matched capacity and optimization budget. Because transient single-epoch fluctuations are comparable to the differences between variants, best-validation checkpoints are selected without equalizing epoch budgets; the scaling panels therefore compare converged endpoints rather than iso-compute points.

In the water campaign, the per-atom energy weight is $w_E = 1.0$, the force weight is $w_F = 10.0$, and the ESP weight used for the main-text comparisons in Fig. 2 is $w_\varphi = 0.05$; the energy–force-only baseline corresponds to $w_\varphi = 0$. Water-trained scans with $w_\varphi = 0.05$ and the default $w_\varphi = 1.0$ are shown in Figs. S4 and S6, respectively, with the energy-only warm-up lasting 20 epochs ($\delta_E = 10.0$ eV per atom) and Huber thresholds $\delta_F = 1.0$ eV $Å^{-1}$ per component and $\delta_\varphi = 1.0$ V. Per-structure force losses are capped at 10 eV $Å^{-1}$, and potential losses at 50 V. Training uses AdamW with a learning rate of $2 \times 10^{-4}$ and zero weight decay, a batch size of 32, gradient-norm clipping at 100, and 500 epochs. The learning rate decays cosine-wise over the final 150 epochs to 0.2 of its initial value. The selected checkpoint minimizes the validation score $E_{\mathrm{MAE}} + F_{\mathrm{MAE}}$ (meV per atom plus meV $Å^{-1}$), with $\kappa = 0.25$ Å and random seed 42.

## Datasets and splits

The datasets and their structure-level training/validation/test splits are summarized in the following Table S2.

| Dataset | Train / val / test | Total | Notes |
| --- | --- | ---: | --- |
| $\mathcal{D}_{\text{water}}$ (l0) | 15,091 / 841 / 828 | 16,760 | All $H_2O$ ($Z = 1, 8$); $Q = 0, M = 1$: 13,509 / 751 / 750. |
| $\mathcal{D}_{\text{water}}$ (l2) | 13,509 / 751 / 750 | 15,010 | $Q = 0, M = 1$ subset of water l0 (neutral singlets). |
| $\mathcal{D}_{\text{15k}}$ (l0) | 12,004 / 1,500 / 1,501 | 15,005 | v1 original; same split sizes as l1 (mostly $Z \leq 36$). |
| $\mathcal{D}_{\text{15k}}$ (l1) | 12,004 / 1,500 / 1,501 | 15,005 | $Z \leq 36$; mixed Q/S; $Q = 0, M = 1$: 8,522 / 1,077 / 1,057. |
| $\mathcal{D}_{\text{15k}}$ (l2) | 8,522 / 1,077 / 1,057 | 10,656 | l1 restricted to $Q = 0, M = 1$ (neutral singlets). |
| $\mathcal{D}_{\text{15k-noN}}$ | 11,308 / 1,409 / 1,388 | 14,105 | l1 with N ($Z = 7$) removed (696 / 91 / 113); mixed Q/S. |
| $\mathcal{D}_{\text{200k}}$ (l0) | 160,028 / 19,977 / 19,995 | 200,000 | v1 m200000 original. |
| $\mathcal{D}_{\text{200k}}$ (l1) | 151,737 / 18,931 / 18,982 | 189,650 | $Z \leq 36$ (observed $Z \leq 32$); Q/S not analyzed. |

Table S2: Dataset and structure-level training/validation/test splits. Datasets follow the main-text notation $\mathcal{D}_{\text{water}}$, $\mathcal{D}_{\text{15k}}$, $\mathcal{D}_{\text{15k-noN}}$, and $\mathcal{D}_{\text{200k}}$; l0/l1/l2 denote filtering levels. Counts are numbers of structures.

### Water-box molecular dynamics and structural analysis

A periodic 512-molecule water box was simulated at 295 K with a 0.5 fs timestep. O–O, O–H, and H–H radial distribution functions and the O–H–O angular distribution were computed from the trajectory and compared with reference profiles (*50, 51*).

### ESP grids and RESP-style charge fitting

Potential grids are evaluated against ORCA references after one constant anchor per structure.

## S3. Additional generalization analyses and probe-response scans

### Scaling behavior on molecular data

Fig. S1 reports scaling on $\mathcal{D}_{\text{water}}$ (A–D) for size1–size4 arms and on $\mathcal{D}_{\text{15k}}$ (E–H) for size1–size3 arms, trained under the common energy–force protocol. The plotted trajectories show all 500 epochs. Panels A and E track validation energy and force MAE versus epoch; panels B and F show $\Delta\varphi$ MAE versus epoch for the respective campaigns; panels C and G resolve energy error by total charge $Q$, where cations remain harder than equal-magnitude anions; panels D and H summarize structure-mean and atom-weighted errors versus parameter count.

Best-validation checkpoints are used without equalizing epoch budgets; all runs use a single seed. Further comparisons and implementation details follow.

### Elemental holdout

For $\mathcal{D}_{\text{15k-noN}}$, all nitrogen-containing structures were removed from $\mathcal{D}_{\text{15k}}$ training (Fig. S2, A and B). On the N-containing evaluation set (allN), the N-free SPE(with $\varphi$) model reaches 206 meV $\text{atom}^{-1}$ energy MAE and 278 meV $\text{Å}^{-1}$ force MAE, compared with 1209 meV $\text{atom}^{-1}$ and 483 meV $\text{Å}^{-1}$ for the N-free one-hot baseline; the N-trained SPE(with $\varphi$) model reaches 108 meV $\text{atom}^{-1}$ and 156 meV $\text{Å}^{-1}$. The N-free model therefore substantially reduces energy error relative to the N-free one-hot baseline, while its force error remains larger than that of the N-trained model.

### Unseen-element response and ammoniated electron

The SPE model trained on $\mathcal{D}_{\text{water}}$ predicts the ESP of $NH_3$ with $R^2 = 0.99716$ against the ORCA reference and reproduces its smoothed normalized density map (Fig. S3, A and B), demonstrating element extrapolation beyond the training composition. In the ammoniated-electron cluster, the SPE model reproduces the cavity electrostatic potential and its profile (Fig. S3, C and D), showing that the measure-based representation retains spatial information for cavity-localized excess electrons.

### Few-shot vibrational frequencies

Harmonic frequencies were computed from the mass-weighted Hessian at the equilibrium geometry after projecting out the six translation/rotation modes; $n = 1, 4, 10$ counts the equilibrium structure plus seeded Cartesian displacements up to 0.03 Å. ORCA reference frequencies are compared with the one-hot and SPE(with $\varphi$) predictions for 1, 4, and 10 training structures in Fig. 2C.

### Geometric and probe-response scans

Single-bond and symmetric O–H stretching curves, $\Delta\varphi$ versus probe distance, the H–O–H bending scan, and the hydrogen-bond interaction curve compare the size1–size4 water-trained and size1–size3 15k-trained models against ORCA and ORCA (fine) references (Figs. S4 and S6–S8). Figure S4 shows models trained on $\mathcal{D}_{\text{water}}$ with $w_\varphi = 0.05$; Fig. S5 instead compares five size3 models trained on $\mathcal{D}_{\text{water}}$ with ESP supervision windows All, Short, Mid, Long, and None ($w_\varphi = 0.05$); Fig. S6 shows models trained on $\mathcal{D}_{\text{water}}$ with the default $w_\varphi = 1.0$; Fig. S7 shows models trained on $\mathcal{D}_{15\text{k}}$ with $w_\varphi = 0.05$; and Fig. S8 shows models trained on $\mathcal{D}_{15\text{k}}$ with the default $w_\varphi = 1.0$.

These scans examine extrapolation to compressed bonds, stretched geometries, and varying probe positions. Element-indexed baselines and unconstrained models deviate from the reference trends. From these comparisons, adding the $\varphi$ loss to small, cluster-dominated training sets with limited capacity and without long-range basis functions or relative-energy supervision can weaken the long-range limit; adding relative-energy supervision restores it (Fig. 2, SPE(with $\varphi$ + rel)). Increasing model capacity alone (SPE with $\varphi$, size4) yields a modest improvement to a lower long-range plateau.

### Charge-resolved errors

Charge-resolved energy errors are reported in Fig. S1C, the error grows with charge magnitude $|Q|$, and cations are systematically harder than equal-magnitude anions; the trend persists across model sizes.

### Supplementary figure legends

**Fig. S1.** *Scaling and training dynamics on* $\mathcal{D}_{\text{water}}$ *and* $\mathcal{D}_{15\text{k}}$*.* (*A,E*) Energy and force MAE versus epoch for size1–size4 (Water15k) and size1–size3 (Omol15k) arms. (*B,F*) $\Delta\varphi$ MAE versus epoch. (*C,G*) Energy error by total molecular charge $Q$. (*D,H*) Structure-mean and atom-weighted errors versus parameter count. All plotted trajectories cover 500 training epochs; single seed; best-validation checkpoints.

**Fig. S2.** *Elemental-holdout, surface-potential, and smoothed-normalized-density diagnostics.* (*A*) Raw energy MAE (meV atom$^{-1}$) on the N-containing evaluation set (including N-containing training structures for the N-trained models) for SPE(no $\varphi$), SPE(with $\varphi$), GCT, and one-hot models trained with N or without N (No N). (*B*) Corresponding force MAE (meV Å$^{-1}$). (*C*) Surface-potential maps for $H_2O$ and $(H_2O)_2$ comparing ORCA, SPE(with $\varphi$), and SPE(no $\varphi$), parity plots of SPE(with $\varphi$) $\varphi$ versus ORCA $\varphi$, and smoothed normalized density ($\rho_{\mathrm{norm}}$; units Å$^{-2}$) maps for SPE(with $\varphi$) and SPE(no $\varphi$).

**Fig. S3.** *Unseen-element response and ammoniated electron.* (*A*) $NH_3$ surface-potential maps comparing ORCA and SPE (color scale –2 to 2 V), with a parity plot on the $NH_3$ sampling plane (MAE = 0.789 V; $R^2$ = 0.99716). (*B*) $NH_3$ smoothed normalized density maps ($\rho_{\mathrm{norm}}$; color scale 0 to 0.08 Å$^{-3}$). (*C*) Asinh-scaled $\Delta\varphi$ maps of the $e(NH_3)_{12}^{-}$ cluster ($d_{\mathrm{min}} \geq 0.6$ Å) comparing ORCA and SPE, with a parity plot (MAE = 0.388 V; $R^2$ = 0.95366). (*D*) Cavity potential profile at $z = 0$ Å comparing ORCA and SPE (MAE = 0.166 V; $R^2$ = 0.99063).

**Fig. S4.** *Geometric and probe-response scans of water trained on $\mathcal{D}_{\mathrm{water}}$ with the $w_{\varphi} = 0.05$.* (*A,B*) Single-bond and symmetric O–H stretch curves; (*C,D*) $\Delta\varphi$ versus probe distance at $r = 0.85$ Å; (*E,F*) $\Delta\varphi$ versus probe distance at $r = 1.40$ Å; (*G*) H–O–H bending curves with the ORCA angle 104.97° marked; (*H*) hydrogen-bond interaction curves compared with ORCA and ORCA (fine) references; size1, size2, size3, and size4 models are shown.

**Fig. S5.** *ESP-window ablation of five size3 models trained on $\mathcal{D}_{\mathrm{water}}$ with $w_{\varphi} = 0.05$.* (*A,B*) Single-bond and symmetric O–H stretch energy curves. (*C–F*) $\Delta\varphi$ versus probe distance at r = 0.85 and 1.40 Å. (*G*) H–O–H bending energy versus angle, with the ORCA angle 104.97° marked. (*H*) Hydrogen-bond interaction energy versus O···O distance. Curves compare the ESP supervision-window variants All, Short, Mid, Long, and None with ORCA and ORCA (fine); all five models are size3.

**Fig. S6.** *Geometric and probe-response scans for models trained on $\mathcal{D}_{\text{water}}$ with default $w_\varphi = 1.0$.* (*A,B*) Single-bond and symmetric O–H stretch curves; (*C,D*) $\Delta\varphi$ versus probe distance at $r = 0.85$ Å; (*E,F*) $\Delta\varphi$ versus probe distance at $r = 1.40$ Å; (*G*) H–O–H bending curves with the ORCA angle 104.97° marked; (*H*) hydrogen-bond interaction curves compared with ORCA and ORCA (fine) references; size1, size2, size3, and size4 models are shown.

**Fig. S7.** *Geometric and probe-response scans for models trained on $\mathcal{D}_{15\text{k}}$ with $w_\varphi = 0.05$.* (*A,B*) Single-bond and symmetric O–H stretch curves; (*C,D*) $\Delta\varphi$ versus probe distance at $r = 0.85$ Å; (*E,F*) $\Delta\varphi$ versus probe distance at $r = 1.40$ Å; (*G*) H–O–H bending curves with the ORCA angle 104.97° marked; (*H*) hydrogen-bond interaction curves compared with ORCA and ORCA (fine) references; size1, size2, and size3 models are shown.

**Fig. S8.** *Geometric and probe-response scans for models trained on $\mathcal{D}_{15\text{k}}$ with the default $w_\varphi = 1.0$.* (*A,B*) Single-bond and symmetric O–H stretch curves; (*C,D*) $\Delta\varphi$ versus probe distance at $r = 0.85$ Å; (*E,F*) $\Delta\varphi$ versus probe distance at $r = 1.40$ Å; (*G*) H–O–H bending curves with the ORCA angle 104.97° marked; (*H*) hydrogen-bond interaction curves compared with ORCA and ORCA (fine) references; size1, size2, and size3 models are shown.

**Fig. S9.** *Additional material and biological benchmarks.* (*A*) T4L ($\omega$B97M-V/def2-TZVPD) cavity maps across $\Delta z$ slices for QM, QM/MM, and SPE rows at −1, 0, and +1 Å. (*B*) Twisted h-BN (20 layers, 5.086°) potential maps at four vertical offsets. (*C*) $Al_{63}Cu_{24}Fe_{13}$ spherical sampling map (sampling sphere diameter ≈ 16.0 nm; radius ≈ 80.017 Å) 1 Å above the surface. (*D*) $\Delta\varphi$ projection as a function of latitude and longitude.

## S4. Material and biological application notes

Fig. S9 provides additional benchmarks for these systems: (A) T4L ($\omega$B97M-V/def2-TZVPD) cavity potential maps across $\Delta z$ slices at −1, 0, and +1 Å comparing QM, QM/MM, and SPE; (B) twisted h-BN (20 layers, 5.086°) potential maps at four vertical offsets (+0.50, +1.16, +1.83, and +2.50 Å); (C) spherical sampling map (sampling sphere diameter ≈ 16.0 nm; radius ≈ 80.017

Å) of the icosahedral $Al_{63}Cu_{24}Fe_{13}$ quasicrystal 1 Å above the surface; and (D) $\Delta\varphi$ projection of the quasicrystal as a function of latitude and longitude.

## Large-scale transfer systems

The large-scale transfer systems are summarized in Table S3. The two twisted h-BN models test long-wavelength moiré modulation in periodic cells containing 101,600 and 99,568 atoms; the icosahedral Al–Cu–Fe quasicrystal is treated as a nonperiodic system surrounded by vacuum, allowing evaluation on aperiodic elemental ordering without periodic-image constraints; the KcsA membrane system contains the protein, DPPC lipids, and $K^+$ ions in a slab geometry that is periodic in $x$ and $y$ but nonperiodic along $z$.

| System | Atoms | Composition | Boundary and cell |
| --- | ---: | --- | --- |
| Twisted h-BN | 101,600 | B 50,800; N 50,800 | 3D PBC; $141.09 \times 112.87 \times 66.60$ Å |
| Al–Cu–Fe QC | 99,967 | Al 62,979; Cu 23,992; Fe 12,996 | Nonperiodic (vacuum); $168.75^3$ $Å^3$ |
| Twisted h-BN (large) | 99,568 | B 49,784; N 49,784 | 3D PBC; $395.06 \times 395.06 \times 6.66$ Å |
| KcsA | 96,631 | H 58,824; C 29,836; O 6,080; N 1,182; P 698; S 8; K 3 | PBC in $x, y$; nonperiodic in $z$; 160 × 160 × 80 Å |

Table S3: Large-scale transfer systems used for the material and biological evaluations.

## Adapting SPE models to symmetrix-XL

We adapted SPE models for execution on the external symmetrix-XL engine (*52*). Each checkpoint is converted to the engine’s MACE-SPE schema-v4 JSON format, preserving the charge-weighted message passing and normalizer (sender weights $Z_j$), charge-weighted readout, code-conditioning embedding, atomic-reference term, and finite-core wrapper. The wrapper uses the erfc kernel with $\kappa = 0.25$ Å, diagonal self and off-diagonal pair terms, and the associated analytic correction convention, ensuring that the exported model reproduces the finite energy of the PyTorch implementation. The JSON is loaded as a symmetrix calculator on the CUDA backend in float32, and energies, forces, and stresses are compared with those of the reference PyTorch SPE calculator before production use. Both implementations use the same $\kappa$, softening, and charge/spin conventions. The adapted models are used for the large-system fields in Fig. 4 and Fig. S9, evaluated within local envelopes with periodic images.

### Na–hP4 electride

The SPE architecture was evaluated on Na–hP4 at 190 GPa. Excess electrons occupy the interstitial 2c cavities of the hP4 cell rather than atomic sites, so the predicted ESP (whose Laplacian yields the charge density up to the permittivity factor) directly probes cavity-localized charge. Maps were taken on the $z = \frac{c}{4}$ plane containing the 2c cage centers, the 2d Na sites, and the 2a Na projections. Each cell was sampled on an $80 \times 80$ grid, tiled $2 \times 2$ to give a $160 \times 160$ grid ($x, y \leq 5.54$ Å). Cage-center potentials were obtained by bilinear interpolation and compared with the $\varphi_i = -V(\mathrm{LOCPOT})$ reference through parity, $R^2$, MAE, RMS, and sign agreement. Because the cell is periodic, each column was referenced to the mean of 2,000 random in-cell points with $d_{\min} > 1$ Å, and points within 1 Å of a nucleus were excluded.

### Twisted h-BN moiré superlattice

Large periodic cells of twisted h-BN with heterogeneous charge environments test the resolution of long-wavelength potential modulation. Two cells were used: a 20-layer stack sampled on four planes 0.50–2.50 Å above the top layer ($95 \times 95$ points at 0.30 Å), and a two-layer stack with a $5.0858^\circ$ twist ($14 \times 14$ moiré cells; moiré period 28.2186 Å), sampled on the interlayer plane at $z = 1.665$ Å over a $4 \times 4$ moiré window (112.9 Å; $283 \times 283$ points at 0.40 Å). Potentials were computed as $\varphi = +\mathrm{partial\ E/partial\ Z(probe)}$, referenced to the field median, masked within 0.5 Å of a nucleus, and compared with the cached reference field (reference $\sigma = 0.267$ V; $P_{98} = 0.741$ V). Probes were evaluated within a local envelope of 10.5–14.5 Å using periodic images from the dual-basis range. For the two-layer system, the field was interpolated periodically from a $100 \times 100$ fractional moiré grid (RMS error 0.06

V). The continuous-charge model retains spatial sensitivity under cell-scale modulation and is invariant to alternative decompositions of the same nuclear charge measure.

### T4L cavity

For the T4L protein cavity, reference electrostatic fields were obtained from QM/MM calculations using ORCA electrostatic embedding with a $\omega$B97M-V/def2-TZVPD QM region of $6.5$ Å (213 QM atoms, 8 link-hydrogen caps, and 5,046 MM point charges; net charge $-1$). The field was evaluated using the `orca_vpot` QM potential plus the MM Coulomb sum. The grid was aligned to the principal axes of the largest cavity and comprised five parallel slabs at $\Delta z = -1$ to $+1$ Å, spanning $\pm 5$ Å with $55 \times 55$ points. The model was evaluated on the 436-atom cluster within $12$ Å of the cavity center, anchored to the center of the $\Delta z = 0$ slab. SPE predictions around the cavity and across central cuts ($e_2 = 0$ Å of the $\Delta z = 0$ slab) were compared with the reference potential profiles over the inner region ($d_{\min} > 1.5$ Å).

### KcsA channel

For the KcsA ion channel, the electrostatic environment along the ion-conduction pathway was evaluated with contributions from the protein, lipid, and $K^+$ ions. The system comprised KcsA (PDB 1BL8; OPM orientation; hydrogens added at pH 7) in 698 DPPC lipids, with three $K^+$ ions in the filter (96,631 atoms; periodic in $x$ and $y$ only; cell $160 \times 160 \times 80$ Å). A vertical section through the pore axis was taken at $y = 80$ Å, with $x \in [35, 125]$ Å and $z \in [5, 75]$ Å at $0.5$ Å spacing ($181 \times 141 = 25,521$ points). Potentials were computed as $\varphi = +\text{partial E}/\text{partial Z(probe)}$, referenced to the section median, masked within $0.5$ Å of any atom, and scaled by the 98th percentile ($18.9$ V). Atoms within $1.5$ Å of the section were overlaid by class (protein, lipid phosphorus, and $K^+$), with OPM membrane limits at $z = 40 \pm 16.2$ Å. Comparison with the reference field tests the representation in flexible, heterogeneous biological environments; additional benchmarks and convergence tests accompany the analysis.

# S5. Current limitations and next steps

## Basis-set superposition error and LCAO discretization

Finite-basis electronic-structure labels are not neutral ground truth. In LCAO calculations, basis-set incompleteness and basis-set superposition error propagate into energies, forces, and ESP targets and can bias relative energies and geometry-dependent responses. The resulting discretization noise is particularly relevant for charge-response quantities, because ESP grids and their derivatives depend on the spatial representation of the density and on the finite basis used to construct the Coulomb potential. Counterpoise correction, basis-set extrapolation, or complete-basis-set benchmarks are therefore required to distinguish representation error from basis-set artifacts.

## Scarcity and standardization of direct ESP datasets

Most large-scale datasets provide energies and forces rather than grid-resolved electrostatic potentials defined under an explicit probe convention. ESP data are not absent: datasets such as OMol25 contain electrostatic information, but their extraction, alignment, normalization, and integration into a common training pipeline remain cumbersome. Compared with electron-density labels, ESP targets are more directly connected to the energy manifold because they are response derivatives of the energy with respect to a vanishing probe charge. ESP should therefore be treated on the same footing as forces and other analytic derivatives, rather than as an auxiliary post-processing quantity. The development of open, standardized ESP datasets and derivative-level training protocols should be a community priority for next-generation charge-aware potentials.

## D3 dispersion corrections

Empirical D3-type dispersion corrections depend on element identity and local coordination rather than solely on the nuclear-charge measure. Directly incorporating such terms would violate SPE under charge splitting and merging. Training labels should consequently avoid D3-corrected energies, or dispersion should be reformulated as a measure-consistent functional so that the learned target preserves the same symmetry.

### Soft self-energy learning

Although the regularized self-energy is analytically finite and well behaved, learning it remains challenging. For high-$Z$ elements, the diagonal self term and the broad charge-dependent energy range can dominate the loss and obscure smaller energy and force signals. Improved parameterization, loss balancing, and numerical conditioning are therefore needed.

### All-electron data and elemental coverage

The practical extension of SPE to high-$Z$ elements is further limited by the scarcity of high-level all-electron reference data. Most available datasets use pseudopotentials whose element-specific core treatment is not naturally compatible with continuous variation of nuclear charge. Extending SPE across the periodic table will therefore require all-electron benchmarks or a well-defined pseudopotential and fractional-charge convention, together with rigorous transfer tests across $Z$.

### Element specificity and native SPE architectures

A separate mapping network that supplies element-specific parameters is a pragmatic compromise, and SPE properties can also be realized through existing equivariant architectures such as MACE. However, this approach can destabilize training: shallow-network fitting may produce abrupt parameter changes when the local charge environment crosses a decision boundary. More fundamentally, it treats charge and elemental information as external conditioning rather than as intrinsic components of the nuclear-charge measure. Future charge-aware models should therefore adopt SPE-native architectures in which element specificity emerges through network propagation and measure-consistent transformations, rather than through auxiliary parameter mappings. Such architectures preserve the charge-splitting and merging symmetries by construction and provide a principled direction for the next generation of MLIPs (or MLIMs).

# Fig. S1

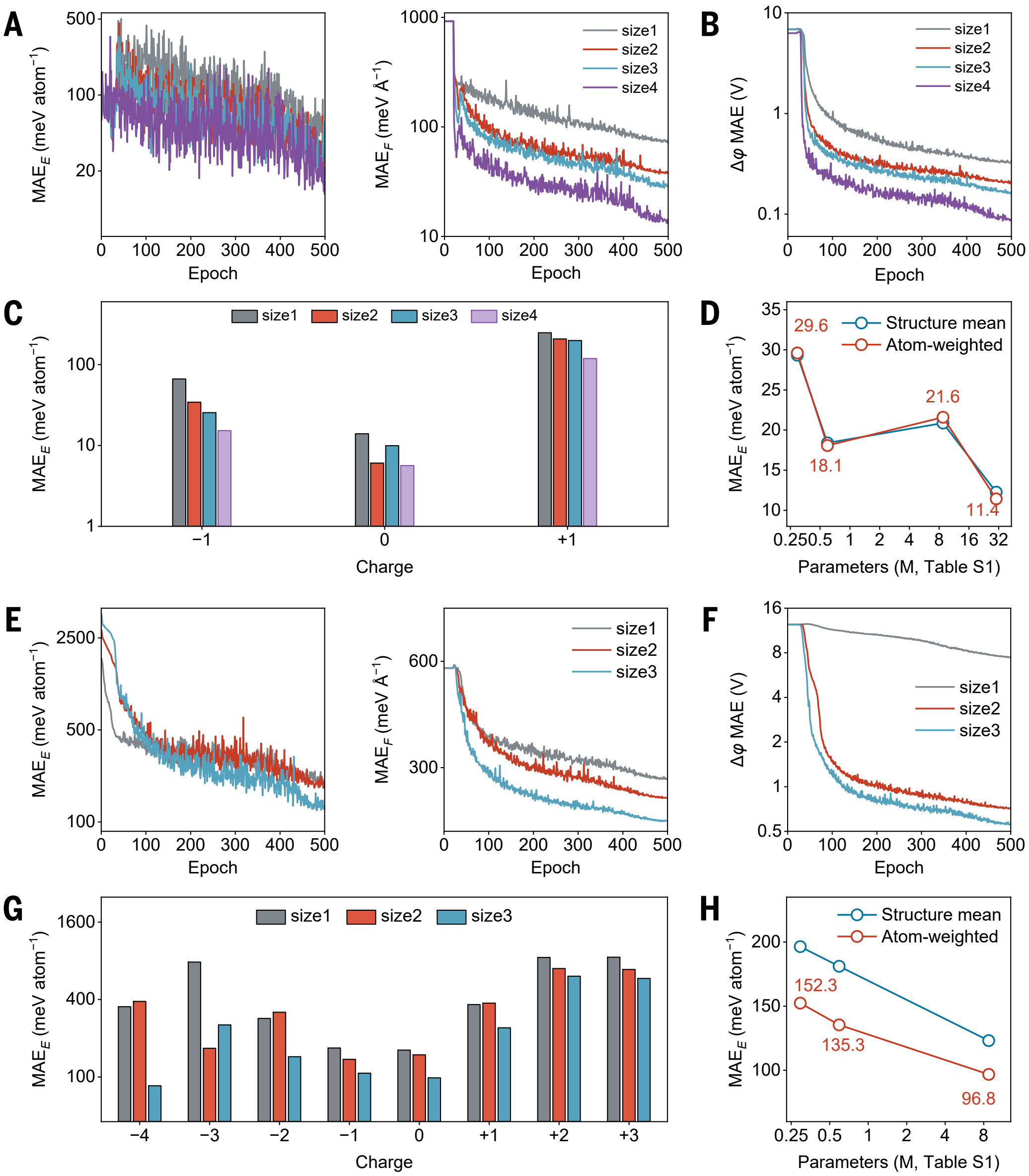

A
$MAE_E$ (meV atom$^{-1}$)
500
100
20
0 100 200 300 400 500
Epoch
$MAE_F$ (meV Å$^{-1}$)
1000
100
10
size1
size2
size3
size4
0 100 200 300 400 500
Epoch
B
$\Delta\varphi$ MAE (V)
10
1
0.1
size1
size2
size3
size4
0 100 200 300 400 500
Epoch
C
$MAE_E$ (meV atom$^{-1}$)
100
10
1
size1 size2 size3 size4
−1 0 +1
Charge
D
$MAE_E$ (meV atom$^{-1}$)
35
30
25
20
15
10
Structure mean
Atom-weighted
29.6
18.1
21.6
11.4
0.25 0.5 1 2 4 8 16 32
Parameters (M, Table S1)
E
$MAE_E$ (meV atom$^{-1}$)
2500
500
100
0 100 200 300 400 500
Epoch
$MAE_F$ (meV Å$^{-1}$)
600
300
size1
size2
size3
0 100 200 300 400 500
Epoch
F
$\Delta\varphi$ MAE (V)
16
8
4
2
1
0.5
size1
size2
size3
0 100 200 300 400 500
Epoch
G
$MAE_E$ (meV atom$^{-1}$)
1600
400
100
size1 size2 size3
−4 −3 −2 −1 0 +1 +2 +3
Charge
H
$MAE_E$ (meV atom$^{-1}$)
200
150
100
Structure mean
Atom-weighted
152.3
135.3
96.8
0.25 0.5 1 2 4 8
Parameters (M, Table S1)

# Fig. S2

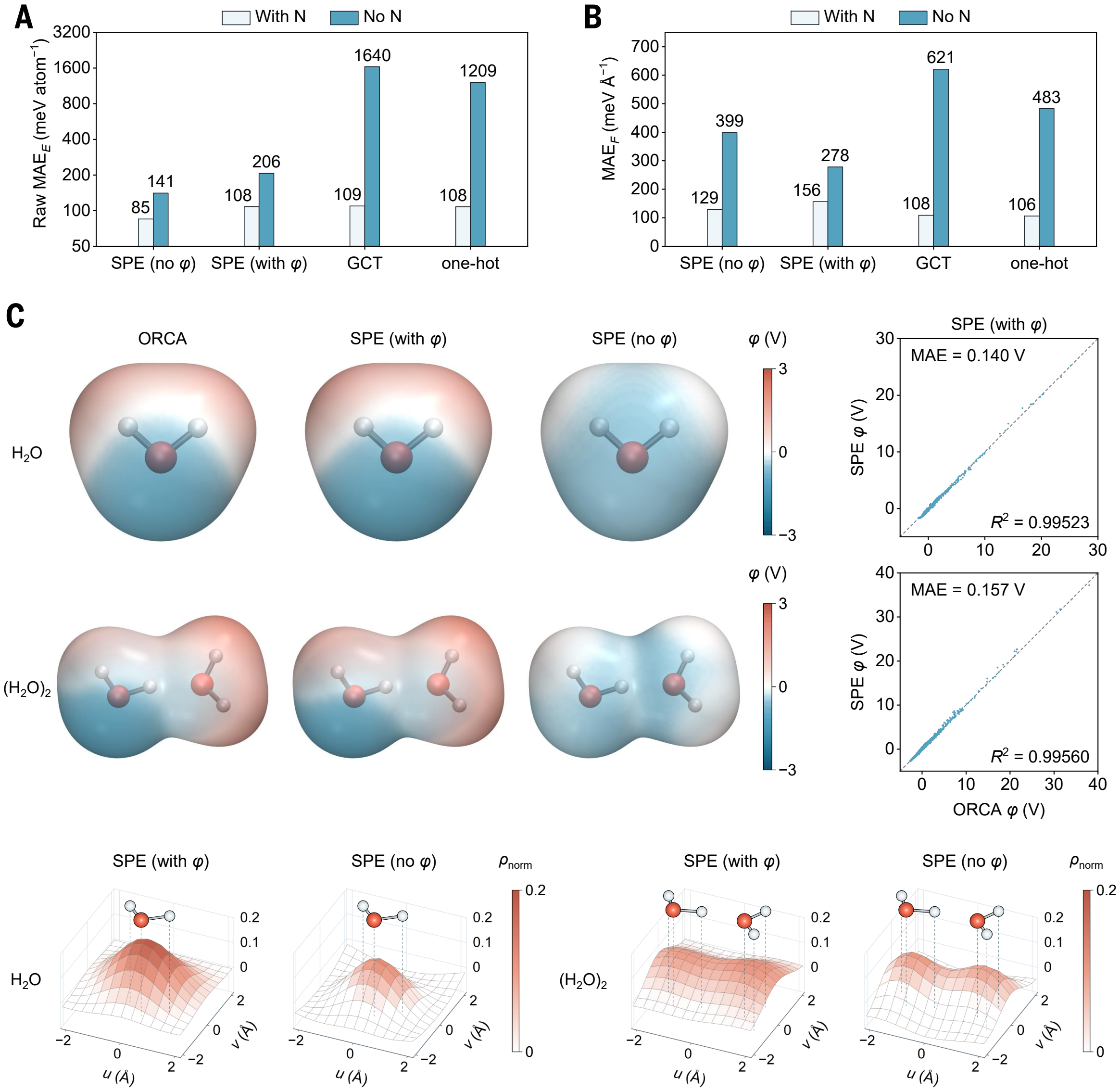

A
With N
No N
Raw $MAE_E$ (meV atom$^{-1}$)
3200
1600
800
400
200
100
50
85 141
108 206
109 1640
108 1209
SPE (no $\varphi$)
SPE (with $\varphi$)
GCT
one-hot
B
With N
No N
$MAE_F$ (meV Å$^{-1}$)
700
600
500
400
300
200
100
0
129 399
156 278
108 621
106 483
SPE (no $\varphi$)
SPE (with $\varphi$)
GCT
one-hot
C
ORCA
SPE (with $\varphi$)
SPE (no $\varphi$)
$\varphi$ (V)
3
0
−3
$H_2O$
SPE (with $\varphi$)
MAE = 0.140 V
$R^2$ = 0.99523
SPE $\varphi$ (V)
30
20
10
0
0 10 20 30
$(H_2O)_2$
$\varphi$ (V)
3
0
−3
MAE = 0.157 V
$R^2$ = 0.99560
SPE $\varphi$ (V)
40
30
20
10
0
0 10 20 30 40
ORCA $\varphi$ (V)
$H_2O$
SPE (with $\varphi$)
0.2
0.1
0
−2 0 2
$u$ (Å)
−2 0 2
$v$ (Å)
SPE (no $\varphi$)
0.2
0.1
0
−2 0 2
$u$ (Å)
−2 0 2
$v$ (Å)
$\rho_{norm}$
0.2
0
$(H_2O)_2$
SPE (with $\varphi$)
0.2
0.1
0
−2 0 2
$u$ (Å)
−2 0 2
$v$ (Å)
SPE (no $\varphi$)
0.2
0.1
0
−2 0 2
$u$ (Å)
−2 0 2
$v$ (Å)
$\rho_{norm}$
0.2
0

# Fig. S3

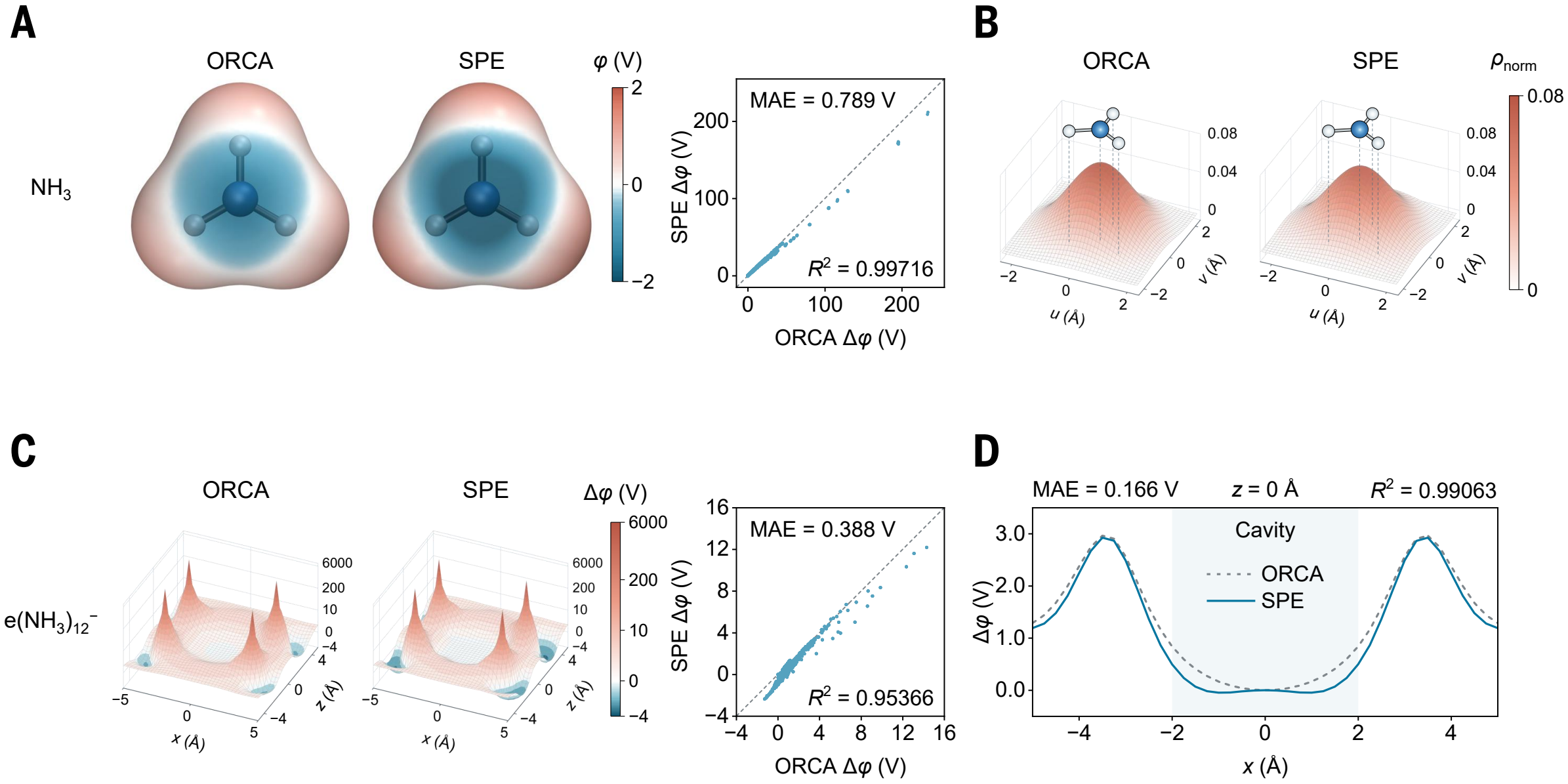

A
ORCA
SPE
$\varphi$ (V)
2
0
−2
$NH_3$
MAE = 0.789 V
$R^2$ = 0.99716
SPE $\Delta\varphi$ (V)
0 100 200
ORCA $\Delta\varphi$ (V)
0 100 200
B
ORCA
SPE
$\rho_{norm}$
0.08
0
0.08
0.04
0
$u$ (Å)
−2 0 2
$v$ (Å)
−2 0 2
0.08
0.04
0
$u$ (Å)
−2 0 2
$v$ (Å)
−2 0 2
C
ORCA
SPE
$\Delta\varphi$ (V)
6000
200
10
0
−4
$e(NH_3)_{12}^-$
6000
200
10
0
−4
$x$ (Å)
−5 0 5
$z$ (Å)
−4 0 4
6000
200
10
0
−4
$x$ (Å)
−5 0 5
$z$ (Å)
−4 0 4
MAE = 0.388 V
$R^2$ = 0.95366
SPE $\Delta\varphi$ (V)
−4 0 4 8 12 16
ORCA $\Delta\varphi$ (V)
−4 0 4 8 12 16
D
MAE = 0.166 V
$z$ = 0 Å
$R^2$ = 0.99063
Cavity
ORCA
SPE
$\Delta\varphi$ (V)
0.0 1.0 2.0 3.0
$x$ (Å)
−4 −2 0 2 4

# Fig. S4

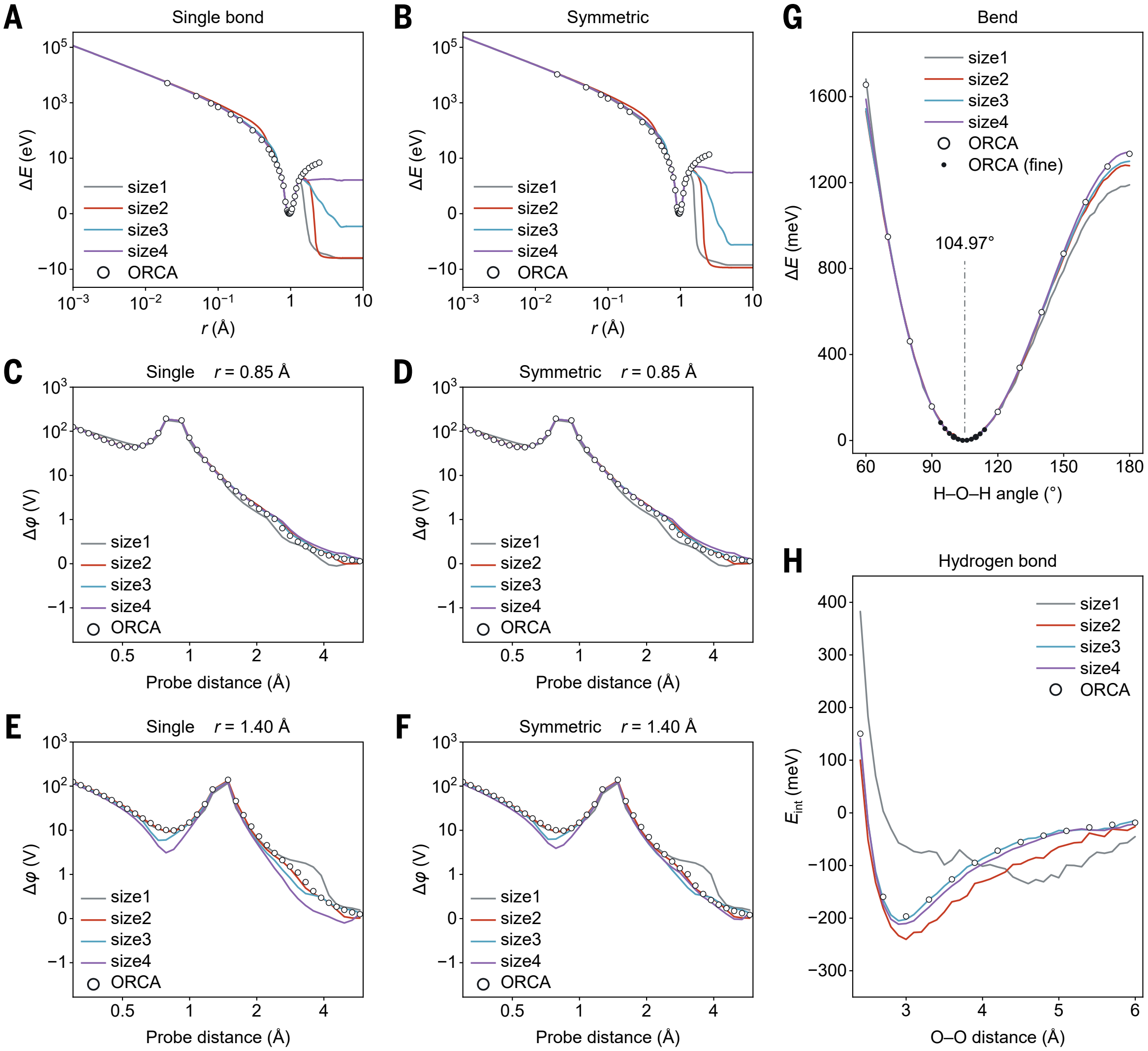

A
Single bond
$\Delta E$ (eV)
$10^5$
$10^3$
10
0
−10
size1
size2
size3
size4
ORCA
$10^{-3}$
$10^{-2}$
$10^{-1}$
1
10
$r$ (Å)
B
Symmetric
$\Delta E$ (eV)
$10^5$
$10^3$
10
0
−10
size1
size2
size3
size4
ORCA
$10^{-3}$
$10^{-2}$
$10^{-1}$
1
10
$r$ (Å)
C
Single $r$ = 0.85 Å
$\Delta\varphi$ (V)
$10^3$
$10^2$
10
1
0
−1
size1
size2
size3
size4
ORCA
0.5
1
2
4
Probe distance (Å)
D
Symmetric $r$ = 0.85 Å
$\Delta\varphi$ (V)
$10^3$
$10^2$
10
1
0
−1
size1
size2
size3
size4
ORCA
0.5
1
2
4
Probe distance (Å)
E
Single $r$ = 1.40 Å
$\Delta\varphi$ (V)
$10^3$
$10^2$
10
1
0
−1
size1
size2
size3
size4
ORCA
0.5
1
2
4
Probe distance (Å)
F
Symmetric $r$ = 1.40 Å
$\Delta\varphi$ (V)
$10^3$
$10^2$
10
1
0
−1
size1
size2
size3
size4
ORCA
0.5
1
2
4
Probe distance (Å)
G
Bend
$\Delta E$ (meV)
1600
1200
800
400
0
size1
size2
size3
size4
ORCA
ORCA (fine)
104.97°
60
90
120
150
180
H–O–H angle (°)
H
Hydrogen bond
$E_{int}$ (meV)
400
300
200
100
0
−100
−200
−300
size1
size2
size3
size4
ORCA
3
4
5
6
O–O distance (Å)

# Fig. S5

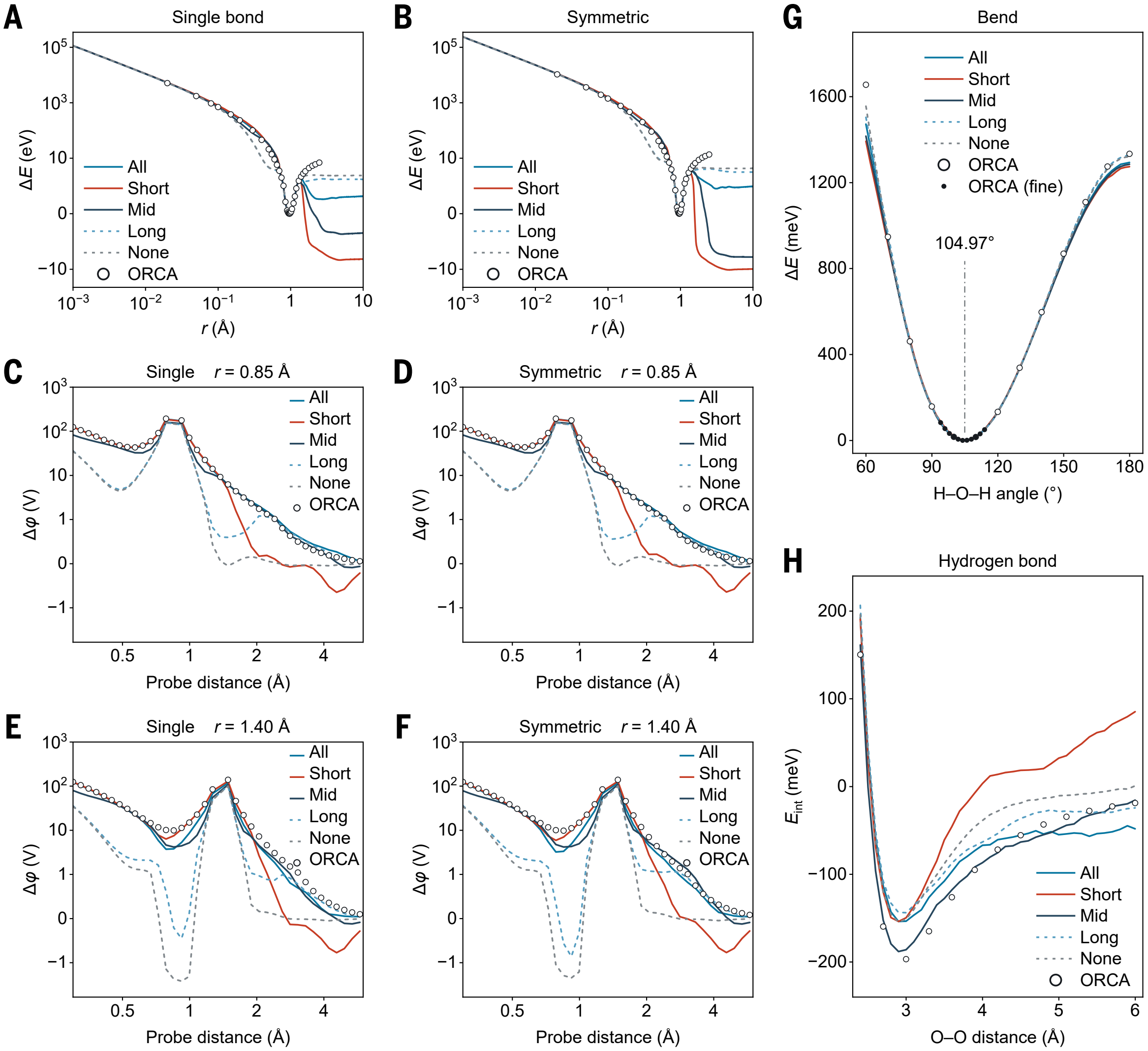

A
Single bond
$\Delta E$ (eV)
$10^5$
$10^3$
10
0
−10
All
Short
Mid
Long
None
ORCA
$10^{-3}$
$10^{-2}$
$10^{-1}$
1
10
$r$ (Å)
B
Symmetric
$\Delta E$ (eV)
$10^5$
$10^3$
10
0
−10
All
Short
Mid
Long
None
ORCA
$10^{-3}$
$10^{-2}$
$10^{-1}$
1
10
$r$ (Å)
C
Single $r$ = 0.85 Å
$\Delta\varphi$ (V)
$10^3$
$10^2$
10
1
0
−1
All
Short
Mid
Long
None
ORCA
0.5
1
2
4
Probe distance (Å)
D
Symmetric $r$ = 0.85 Å
$\Delta\varphi$ (V)
$10^3$
$10^2$
10
1
0
−1
All
Short
Mid
Long
None
ORCA
0.5
1
2
4
Probe distance (Å)
E
Single $r$ = 1.40 Å
$\Delta\varphi$ (V)
$10^3$
$10^2$
10
1
0
−1
All
Short
Mid
Long
None
ORCA
0.5
1
2
4
Probe distance (Å)
F
Symmetric $r$ = 1.40 Å
$\Delta\varphi$ (V)
$10^3$
$10^2$
10
1
0
−1
All
Short
Mid
Long
None
ORCA
0.5
1
2
4
Probe distance (Å)
G
Bend
$\Delta E$ (meV)
1600
1200
800
400
0
All
Short
Mid
Long
None
ORCA
ORCA (fine)
104.97°
60
90
120
150
180
H–O–H angle (°)
H
Hydrogen bond
$E_{int}$ (meV)
200
100
0
−100
−200
All
Short
Mid
Long
None
ORCA
3
4
5
6
O–O distance (Å)

# Fig. S6

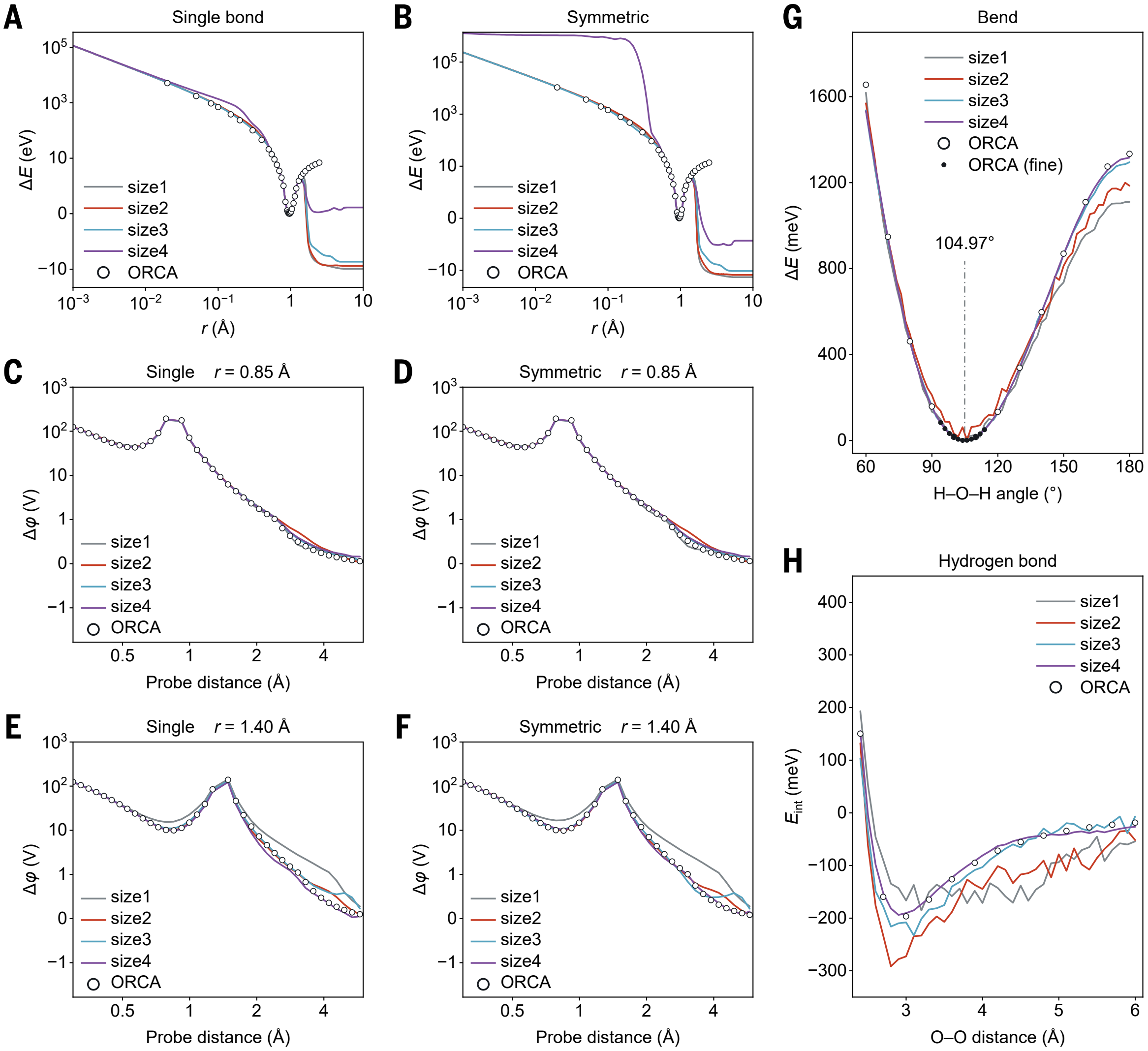

A
Single bond
$10^5$
$10^3$
10
0
−10
$\Delta E$ (eV)
size1
size2
size3
size4
ORCA
$10^{-3}$
$10^{-2}$
$10^{-1}$
1
10
$r$ (Å)
B
Symmetric
$10^5$
$10^3$
10
0
−10
$\Delta E$ (eV)
size1
size2
size3
size4
ORCA
$10^{-3}$
$10^{-2}$
$10^{-1}$
1
10
$r$ (Å)
C
Single $r$ = 0.85 Å
$10^3$
$10^2$
10
1
0
−1
$\Delta\varphi$ (V)
size1
size2
size3
size4
ORCA
0.5
1
2
4
Probe distance (Å)
D
Symmetric $r$ = 0.85 Å
$10^3$
$10^2$
10
1
0
−1
$\Delta\varphi$ (V)
size1
size2
size3
size4
ORCA
0.5
1
2
4
Probe distance (Å)
E
Single $r$ = 1.40 Å
$10^3$
$10^2$
10
1
0
−1
$\Delta\varphi$ (V)
size1
size2
size3
size4
ORCA
0.5
1
2
4
Probe distance (Å)
F
Symmetric $r$ = 1.40 Å
$10^3$
$10^2$
10
1
0
−1
$\Delta\varphi$ (V)
size1
size2
size3
size4
ORCA
0.5
1
2
4
Probe distance (Å)
G
Bend
1600
1200
800
400
0
$\Delta E$ (meV)
size1
size2
size3
size4
ORCA
ORCA (fine)
104.97°
60
90
120
150
180
H–O–H angle (°)
H
Hydrogen bond
400
300
200
100
0
−100
−200
−300
$E_{int}$ (meV)
size1
size2
size3
size4
ORCA
3
4
5
6
O–O distance (Å)

# Fig. S7

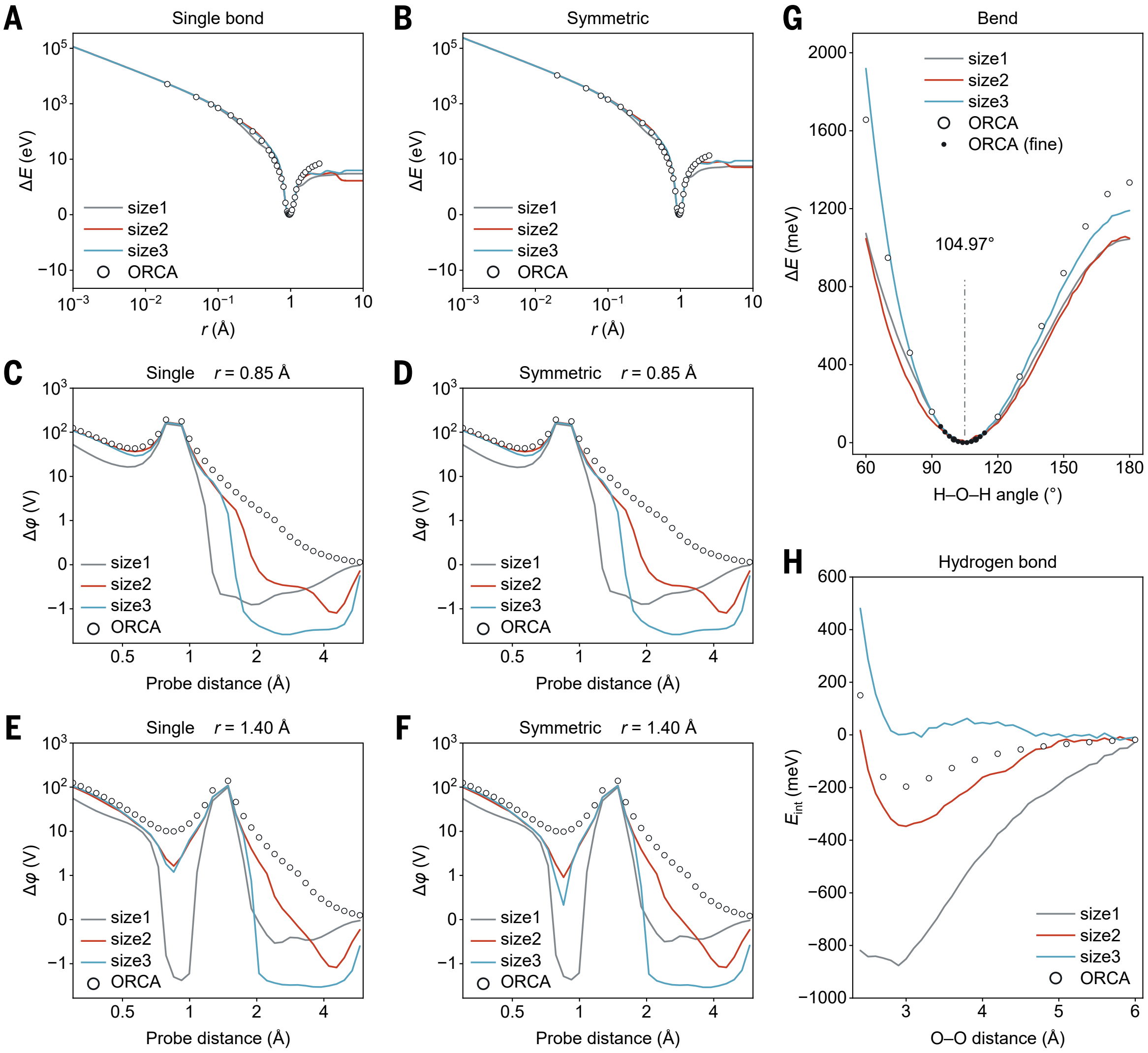

A
Single bond
ΔE (eV)
10^5
10^3
10
0
−10
10^−3
10^−2
10^−1
1
10
r (Å)
size1
size2
size3
ORCA
B
Symmetric
ΔE (eV)
10^5
10^3
10
0
−10
10^−3
10^−2
10^−1
1
10
r (Å)
size1
size2
size3
ORCA
C
Single r = 0.85 Å
Δφ (V)
10^3
10^2
10
1
0
−1
0.5
1
2
4
Probe distance (Å)
size1
size2
size3
ORCA
D
Symmetric r = 0.85 Å
Δφ (V)
10^3
10^2
10
1
0
−1
0.5
1
2
4
Probe distance (Å)
size1
size2
size3
ORCA
E
Single r = 1.40 Å
Δφ (V)
10^3
10^2
10
1
0
−1
0.5
1
2
4
Probe distance (Å)
size1
size2
size3
ORCA
F
Symmetric r = 1.40 Å
Δφ (V)
10^3
10^2
10
1
0
−1
0.5
1
2
4
Probe distance (Å)
size1
size2
size3
ORCA
G
Bend
ΔE (meV)
2000
1600
1200
800
400
0
60
90
120
150
180
H–O–H angle (°)
size1
size2
size3
ORCA
ORCA (fine)
104.97°
H
Hydrogen bond
$E_{int}$ (meV)
600
400
200
0
−200
−400
−600
−800
−1000
3
4
5
6
O–O distance (Å)
size1
size2
size3
ORCA

# Fig. S8

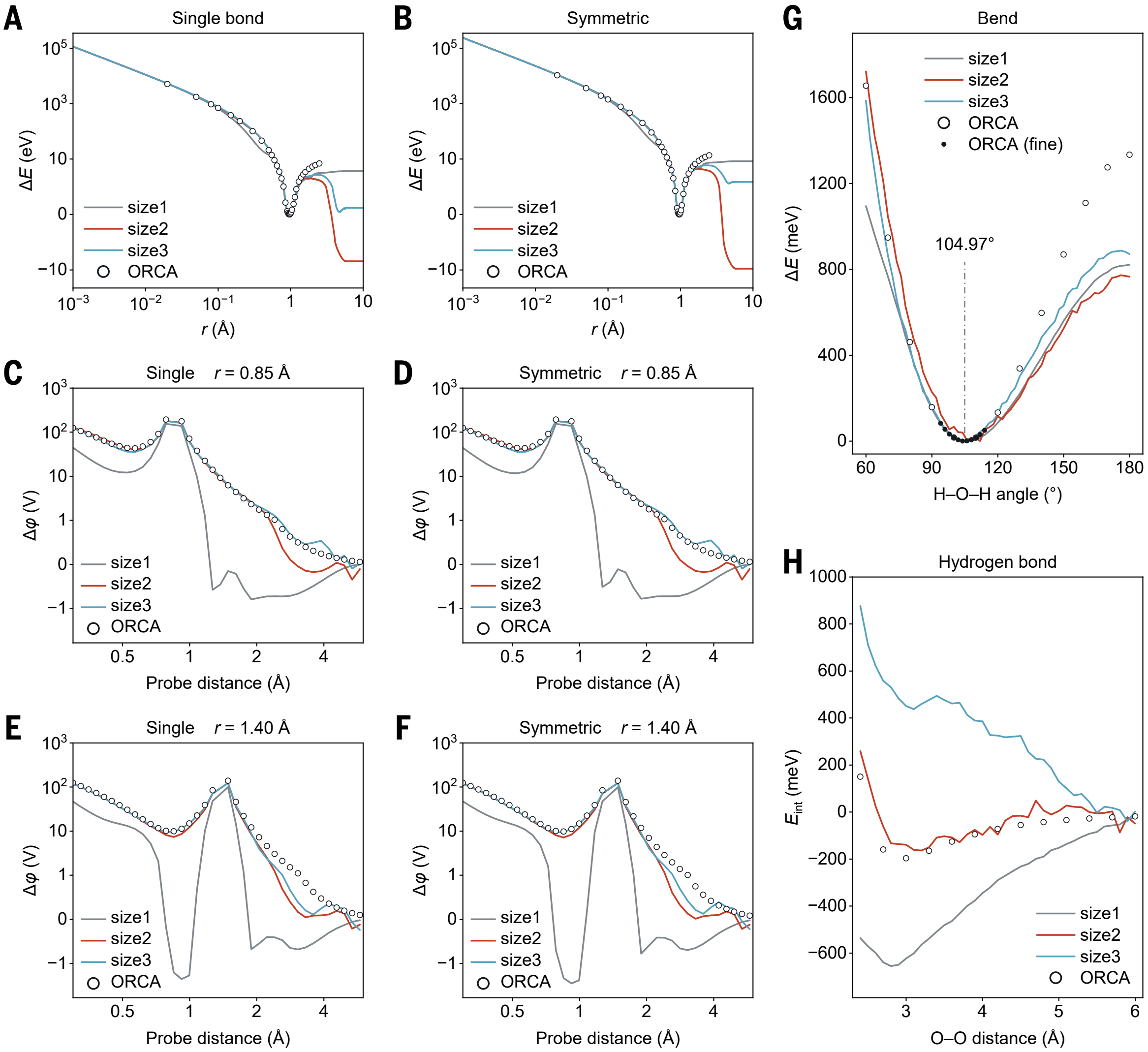

A
Single bond
ΔE (eV)
$10^5$
$10^3$
10
0
−10
$10^{-3}$
$10^{-2}$
$10^{-1}$
1
10
r (Å)
size1
size2
size3
ORCA
B
Symmetric
ΔE (eV)
$10^5$
$10^3$
10
0
−10
$10^{-3}$
$10^{-2}$
$10^{-1}$
1
10
r (Å)
size1
size2
size3
ORCA
C
Single r = 0.85 Å
Δφ (V)
$10^3$
$10^2$
10
1
0
−1
0.5
1
2
4
Probe distance (Å)
size1
size2
size3
ORCA
D
Symmetric r = 0.85 Å
Δφ (V)
$10^3$
$10^2$
10
1
0
−1
0.5
1
2
4
Probe distance (Å)
size1
size2
size3
ORCA
E
Single r = 1.40 Å
Δφ (V)
$10^3$
$10^2$
10
1
0
−1
0.5
1
2
4
Probe distance (Å)
size1
size2
size3
ORCA
F
Symmetric r = 1.40 Å
Δφ (V)
$10^3$
$10^2$
10
1
0
−1
0.5
1
2
4
Probe distance (Å)
size1
size2
size3
ORCA
G
Bend
ΔE (meV)
1600
1200
800
400
0
60
90
120
150
180
H–O–H angle (°)
104.97°
size1
size2
size3
ORCA
ORCA (fine)
H
Hydrogen bond
$E_{int}$ (meV)
1000
800
600
400
200
0
−200
−400
−600
3
4
5
6
O–O distance (Å)
size1
size2
size3
ORCA

# Fig. S9

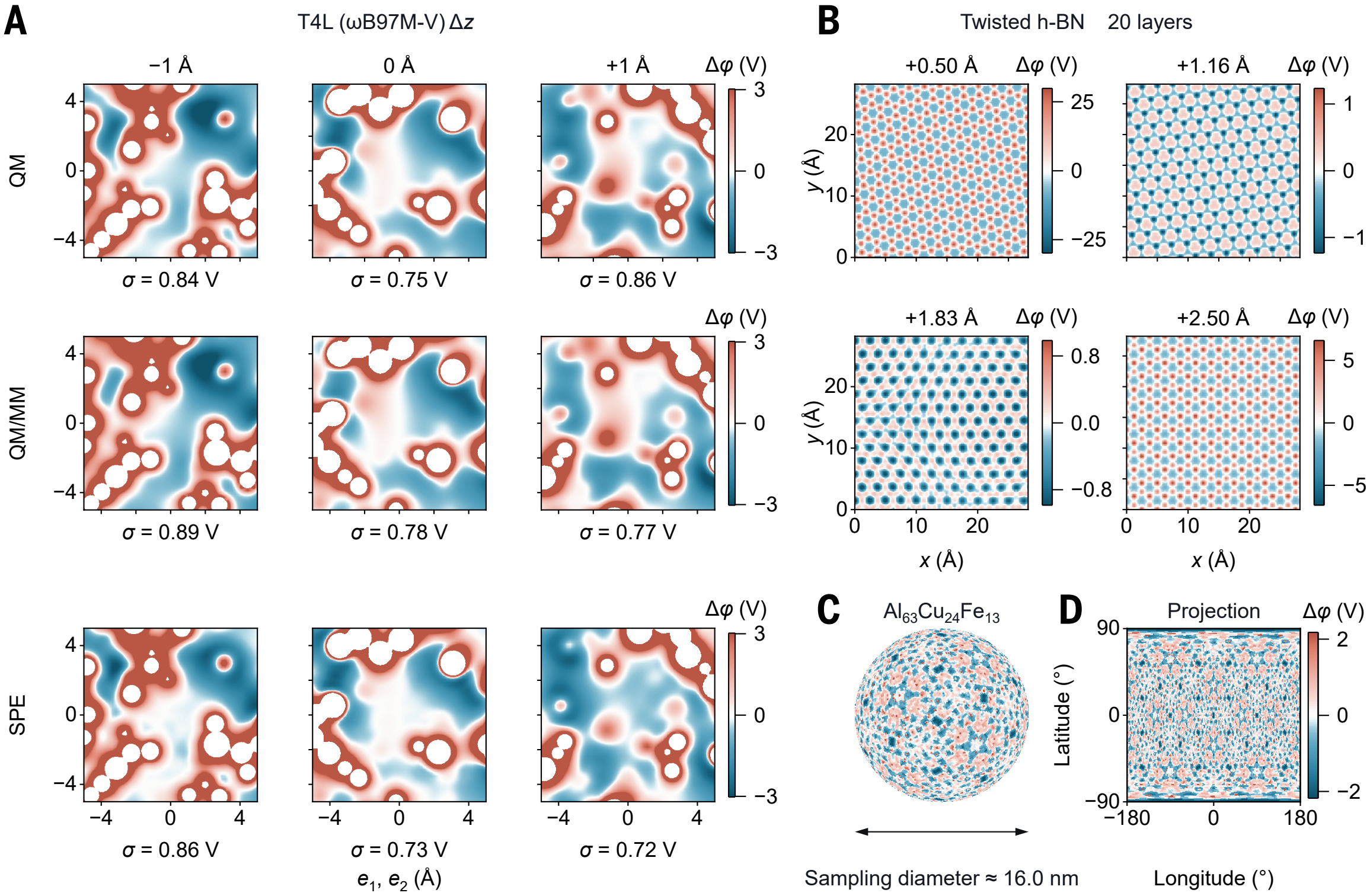

A
T4L (ωB97M-V) Δz
−1 Å
0 Å
+1 Å
Δφ (V)
3
0
−3
QM
4
0
−4
σ = 0.84 V
σ = 0.75 V
σ = 0.86 V
Δφ (V)
3
0
−3
QM/MM
4
0
−4
σ = 0.89 V
σ = 0.78 V
σ = 0.77 V
Δφ (V)
3
0
−3
SPE
4
0
−4
−4 0 4
−4 0 4
−4 0 4
σ = 0.86 V
σ = 0.73 V
σ = 0.72 V
$e_1$, $e_2$ (Å)
B
Twisted h-BN 20 layers
+0.50 Å
Δφ (V)
25
0
−25
y (Å)
20
10
0
+1.16 Å
Δφ (V)
1
0
−1
+1.83 Å
Δφ (V)
0.8
0.0
−0.8
y (Å)
20
10
0
0 10 20
x (Å)
+2.50 Å
Δφ (V)
5
0
−5
0 10 20
x (Å)
C
$Al_{63}Cu_{24}Fe_{13}$
Sampling diameter ≈ 16.0 nm
D
Projection
Δφ (V)
2
0
−2
Latitude (°)
90
0
−90
−180 0 180
Longitude (°)